\documentclass[11pt]{article}

\usepackage[T1]{fontenc}
\usepackage[utf8]{inputenc}
\usepackage{lmodern}
\usepackage[a4paper,margin=2.5cm]{geometry}

\usepackage{amsmath,amssymb,bm}

\usepackage{setspace}
\usepackage{graphicx}
\usepackage{booktabs}

\usepackage[round]{natbib}
\usepackage{amsthm}

\usepackage{algorithm}
\usepackage{algpseudocode}
\usepackage{tikz}

\allowdisplaybreaks

\newcommand{\indep}{\perp\!\!\!\perp}

\usepackage{authblk}
\usepackage[colorlinks=true,allcolors=blue]{hyperref}

\title{Bi-directed graph models for multivariate distributions with Pareto margins}
\author[1]{Carlo Gaetan\thanks{\texttt{gaetan@unive.it}}}
\affil[1]{Department of Environmental Sciences, Informatics and Statistics, Ca' Foscari University of Venice, Italy}
\author[2]{Amerigo Novaro\thanks{\texttt{amerigo.novaro@phd.unipd.it}}}
\author[2]{Alberto Roverato\thanks{\texttt{alberto.roverato@unipd.it}}}
\affil[2]{Department of Statistical Sciences, University of Padova, Italy}
\date{}

\begin{document}

\newtheorem{theorem}{Theorem}
\newtheorem{proposition}[theorem]{Proposition}
\newtheorem{lemma}[theorem]{Lemma}
\newtheorem{corollary}[theorem]{Corollary}
\theoremstyle{definition}
\newtheorem{definition}{Definition}
\newtheorem{example}{Example}

\maketitle

\begin{abstract}
There is growing interest in modeling data with power-law tails, in particular in applications such as finance and climate science, when we want to quantify the probability of a joint extreme event. For a single random variable, the Pareto-type distribution family is a popular model for heavy-tailed data. However, extending this to higher dimensions is non-trivial. We revisit the well-known representation of a Pareto random variable as the ratio of independent exponentially distributed and Gamma-distributed random variables to specify a multivariate distribution whose univariate marginals are Pareto-type, and such that independence relationships are uniquely identified by the vanishing of certain parameters. Thus, we can define Pareto-type graphical models for marginal independence, represented by graphs with bi-directed edges. We further show that, in addition to marginal independence relationships, in these models the independence graph also encodes certain conditional independencies where the conditioning event is that certain variables exceed specified thresholds. This type of conditioning event is typically of interest in extreme value theory, and we discuss the application of this distribution in this context, with special attention to the different roles of asymptotically independent and asymptotically dependent pairs. In order to fit our model to data, we implement a clique-based composite likelihood approach that reduces the computational cost with respect to a full likelihood approach. The proposed methodology is then assessed through a simulation study and illustrated by a real data application.
\end{abstract}


\section{Introduction}
Heavy-tailed distributions are probability models that are used to describe tail behavior. In statistics, the multivariate Pareto type II distribution \citep{Nayak_1987, RJ-2021-090} is commonly adopted to model heavy-tailed dependence structures, particularly in applications such as economics, where understanding joint tail behavior in multivariate settings is of primary interest \citep[see, e.g.,][]{arendarczyk2018joint}. For a random vector, this class of models can be specified through the joint survival function, following \citet{arnold1983}, \citet{yeh2004some} and \citet{Su_Furman_2017}, where the joint survival function is expressed as a product of marginal and lower-dimensional survival functions. However, these specifications provide only limited flexibility in modeling heterogeneous dependence structures. \citet{arkolakis2025multivariate} and \citet{arnold2015univariate} consider symmetric dependence structures among the variables, while \citet{Su_Furman_2017} assumes a fixed number of latent variables to characterize the dependence structure. 
Moreover, many approaches in the literature require a known dependence structure between the observed variables. 

Heavy-tailed distributions can be particularly useful in multivariate extreme value theory \citep[see][for an introduction]{de2006extreme}, which focuses on the joint tail behavior of a random vector, in particular, on whether dependence persists in the tail limit. When dealing with multivariate extremes, the focus is on exceedances, and therefore the analysis is based on the joint survival function. However, it is common to consider the multivariate Pareto arising as a threshold limit, which is naturally defined on an L-shaped support. In contrast, we consider distributions of non-negative random variables, with support given by the product of the marginal spaces, and with \textit{generalized Pareto} (GP) margins. Therefore, the distribution we consider should not be confused with the \textit{multivariate generalized Pareto distribution} (MGPD), which in the literature refers to a specific family with GP tails and precise stability properties \citep{rootzen2006, Kiriliouk02012019}, whereas our joint family is not generally threshold-stable.

We consider a distribution that extends the model of \citet{arnold1983} by specifying the survival function as a factorization of terms associated with groups of variables, as in \citet{Su_Furman_2017}. These terms involve only subsets of the variables and are associated with a factor-specific parameter. Specifically, our distribution can be interpreted through the generating framework for Gamma-driven Pareto vectors described in \citet{bacro2025}, exploiting the exponential–Gamma representation as in \citet{lescart2026}. This framework is based on a hierarchical construction \citep{reiss2007statistical} in which a Gamma-distributed latent rate mixes an exponential distribution and yields a GP marginal distribution
\begin{equation}
    X \mid L \sim \text{Exp}(L), \quad  L \sim \text{Gamma}(\alpha,\beta) \quad \Rightarrow \quad X \sim \text{GP}(1/\alpha, \beta/\alpha).
\label{eq:ger}
\end{equation}
Here $\mathrm{Gamma}(\alpha,\beta)$ uses shape $\alpha$ and rate $\beta$, while $\mathrm{Exp}(L)$ uses rate $L$. Extending this construction to the multivariate setting, \citet{bacro2025} define each variable as the componentwise ratio $X_j = E_j/L_j$, where the variables $E_j\sim\mathrm{Exp}(1)$ are mutually independent and independent of the latent Gamma variables $L_j\sim\text{Gamma}(\alpha_j,\beta_j)$, with positive parameters. They refer to the resulting random vector as a \textit{Gamma-Mixture Generalized Pareto Distribution} and our modeling proposal is recovered through a specific construction of the latent Gamma variables.

Since our aim is to model heterogeneous dependence patterns in random vectors, we exploit graphical models, a framework in which the dependence structure of a statistical model is encoded through a graph, as described in \citet{maathuis2018handbook}, with vertices representing observed variables. Graphical models have been applied to multivariate Pareto distributions mainly in multivariate extremes, as in \citet{engelke2020graphical} (see also  \citet{engelke2024graphical_multivariate} for a comprehensive review of the latest advancements). They proposed extremal graphical models for variables exhibiting pairwise dependence also asymptotically, under the hypothesis of regular variation of the joint distribution. This framework leads to undirected graphs that encode conditional independence relationships. However, interpreting these conditional independencies through graph separation is less straightforward than in the classical theory of undirected graphical models, since the graph relies on the notion of extremal conditional independence \citep{engelke2020graphical}. In connected extremal graphical models, every pair of variables is asymptotically dependent. Such models therefore do not represent marginal independence between variables in the same connected component. For this reason, a graphical interpretation based on marginal dependencies, rather than conditional ones, can be useful for studying sub-asymptotic relationships. We encode these marginal dependence patterns through a factorization of the joint survival function. Similar ideas are found in \textit{Cumulative Distribution Networks} (CDNs) \citep{JMLR:v12:huang11a}, which are based on a factorization of the joint cdf instead of the joint survival function. Graphical models have also been considered in other works on extremes \citep{farrell2024conditional, papastathopoulos2026geometric}. These approaches use different graphical constructions, whereas we specify a joint distribution with exact Pareto type II margins.

The purpose of this work is to specify a multivariate distribution within the framework of \citet{bacro2025} and \citet{Su_Furman_2017}, but with the dependence structure of the observed variables represented through a graph. This specification allows us to characterize dependence relationships directly through the graph and to study their properties under exceedance conditioning. Moreover, existing models may face limitations when the dependence structure becomes more complex. They can require specifying the dependencies a priori or suffer from identifiability and computational issues in high-dimensional settings. In order to fit our model to data, we consider a candidate graph and we implement a composite likelihood approach based on its cliques, which reduces the computational cost with respect to a full likelihood approach, preserving identifiability and, under suitable conditions, consistency.

This specification is also motivated by real data applications. In particular, \citet{engelke2024graphical_multivariate} analyze flight delay data in the United States, where they study the structure of conditional dependence in the tails. This dataset contains records of domestic flights in the United States \citep{hentschel2022}, covering the period from 2005 to 2020. For each airport, the data consist of the daily accumulated positive flight delays. We are interested in studying large delays, a regime in which the marginal Pareto assumption is reasonable, also when they occur only at some of the airports, identifying which pairs of variables are marginally dependent and which are not, and assessing their asymptotic behavior. \citet{engelke2024graphical_multivariate} considered a connected extremal graphical model, in which every pair is dependent, also asymptotically, and dependence between some pairs vanishes only after conditioning on the remaining airports. However, by evaluating independence among the variables, we find evidence compatible with marginal independence for some pairs. Our modeling proposal considers joint exceedances and is useful for capturing hybrid dependence structures. In this application, when considering joint extremes over high thresholds, the margins can be modeled as Pareto, whereas the dependence structure may vary across pairs of variables, both in strength and in asymptotic behavior. The proposed model allows for this heterogeneity. Moreover, representing these dependence relationships through a graph provides an intuitive description of the global dependence structure in terms of local interactions, which is particularly useful when the number of variables is large.

The remainder of the paper is organized as follows. Section \ref{sec:due} provides background on the main topics. Section \ref{sec:tre} presents the multivariate distribution with Pareto margins and its main properties. Section \ref{sec:graf} discusses independence relationships and the related bi-directed graph model. Section \ref{sec:ext} describes the distribution in multivariate extremes. Section \ref{sec:inf} presents the estimation and the inferential procedure. Section \ref{sec:results} reports results from both simulation studies and real-data applications. Section \ref{sec:concl} discusses the main results and future directions.

\section{Background}
\label{sec:due}
For a finite set $V=\{1,\dots,p\}$ with cardinality  $|V|=p$, let $X_V$ be a $p$-dimensional random vector. For any non-empty subset $A \subseteq V$, we write $X_A = (X_j,\, j \in A)$ for the corresponding subvector. Relations and operations on the vector $X_A$ are applied component-wise: for example $X_A \le x_A$ and $X_A > x_A$ denote $X_i \leq x_i$ and $X_i > x_i$, for every $i \in A$, respectively. The joint cdf will be denoted by $F(x_A)=\mathrm{Pr}(X_A\le x_A)$ and the joint survival function by $\bar{F}(x_A)=\mathrm{Pr}(X_A> x_A)$. 

\subsection{Generalized Pareto distribution}
The GP distribution  is a commonly used distribution  for modeling exceedances over a high threshold \citep{coles2001introduction}. Its survival function is defined by
\begin{equation}
\label{eq:gp}
    \bar{F}(x)=\left\{
\begin{array}{lc}
	(1+\xi x/\sigma)_+^{-1/\xi},&  \mbox{for } \xi\ne 0, \\
	\exp(-x/\sigma), &\mbox{for } \xi = 0,
\end{array}
\right. \qquad x > 0,
\end{equation}
where $\sigma>0$ is the scale parameter, $\xi$ is the shape parameter and $a_+ = \max(a, 0)$. In this case we write $X \sim \mathrm{GP}(\xi,\sigma)$. The extreme value index $\xi$ in \eqref{eq:gp} governs the tail behavior: $\xi=0$ corresponds to a light tail, $\xi > 0$ to a heavy tail, and $\xi < 0$ to a bounded upper tail. In the sequel, we focus on the heavy-tailed case, i.e., when $ \xi >0$.

Setting $\xi = 1/\alpha$ and $\sigma = \lambda/\alpha$, the GP distribution reduces to the Pareto type II with survival function $\bar F(x) = \left(1+x/\lambda\right)^{-\alpha}$. Constructing multivariate distributions with Pareto II margins is not straightforward. A classical approach is the multivariate Pareto distribution of \citet{arnold1983}, with joint survival function
\begin{equation}
\label{eq:primo}
    \bar{F}(x_V) = \left(1+\sum_{j\in V}\frac{x_j}{\lambda_j} \right)^{-\alpha}\qquad \mbox{for }x_V >0,
\end{equation}
where each margin is a Pareto type II with shape $\alpha$ and scale $\lambda_j>0$. This multivariate distribution admits the stochastic representation
$X_V=(X_1,\ldots, X_p) \overset{d}{=} (\lambda_1 E_1/G,\ldots, \lambda_p E_p/G) $, where $E_1,\dots,E_p$ are independent identically distributed exponential  random variables with unit rate  and $G$ is a $\mathrm{Gamma}(\alpha,1)$ random variable, independent of them. It is clear from this representation that the dependence between the components of $X_V$ is induced by $G$. However, the resulting dependence structure is limited in its flexibility, as it is determined by a single parameter, $\alpha$.

\subsection{Graphical models of marginal independence}
We consider graphical models for marginal independence, also known as bi-directed graphical models \citep{cox1996, drton2008binary}, and in this section we review the graphical model theory as required for this paper. 

We denote a bi-directed graph by $\mathcal{G} = (V,E)$, where $V$ is a set of vertices and $E \subseteq \{\{i,j\}: i,j\in V,\ i\neq j\}$ is a set of edges. More specifically, edges are unordered pairs of vertices $\{i,j\}$, with $i \neq j$, which are graphically represented as bi-directed arrows $i \leftrightarrow j$. Two vertices joined by an edge are said to be adjacent, and the boundary of a set $A\subseteq V$ with respect to a graph $\mathcal{G}=(V,E)$, denoted by $\mathrm{bd}_{\mathcal{G}}(A)$, is the set of vertices $i \in V \setminus A$ such that $i$ is adjacent to at least one vertex in $A$. A path in $\mathcal{G}$ is an ordered sequence of distinct vertices such that any two consecutive vertices are adjacent. A cycle is defined as a path with the difference that the first and last vertices coincide. If $A, B, S \subseteq V$ are three pairwise disjoint subsets, then $S$ is said to separate $A$ from $B$ in $\mathcal{G}$ if every path from any vertex in $A$ to any vertex in $B$ contains at least one vertex in $S$. The subgraph of $\mathcal{G}$ induced by $A \subseteq V$ is defined as $\mathcal{G}_A=(A,\{e\in E:e\subseteq A\})$. The graph $\mathcal{G}$ is called complete if $\{i,j\} \in E$ for all distinct $i,j \in V$, and we say that a subset $A \subseteq V$ is complete if $\mathcal{G}_A$ is complete. A clique is a maximally complete subset of $V$, that is, a complete subset $C\subseteq V$ such that there does not exist any complete subset $A\subseteq V$ such that $C \subset A$. The graph $\mathcal{G}$ is connected if every pair of vertices is joined by a path, while a set $A \subseteq V$ is said to be connected if $\mathcal{G}_{A}$ is connected. Any subset $A \subseteq V$ can be uniquely decomposed into the maximal connected components of its induced subgraph, $A = A_{1} \cup \cdots \cup A_{r}$. 

For three pairwise disjoint subsets $A,B,C\subset V$, we write $X_A {\indep} X_B|X_C$ if the random vectors $X_A$ and $X_B$ are conditionally independent given $X_C$. If $C=\emptyset$ we simply write $X_A{\indep} X_B$, which means that $X_A$ and $X_B$ are independent. In bi-directed graphical models, every entry $X_i$ of $X_V$ is associated with a vertex of a bi-directed graph $\mathcal{G}=(V,E)$, and the distribution of $X_V$ is said to satisfy the pairwise dual Markov property with respect to $\mathcal{G}$ if $X_i {\indep} X_j$ for every $i \neq j \in V$ such that $\{i,j\} \notin E$. Furthermore, the distribution of $X_V$ satisfies the dual global Markov property with respect to $\mathcal{G}$ if for any pairwise disjoint $A,B,S \subseteq V$ such that $S$ separates $A$ and $B$ in $\mathcal{G}$ it holds that  $X_A {\indep} X_B| X_{V \setminus(A\cup B\cup S)}$. The global property implies the pairwise one, but the opposite is not true in general, even for positive probability distributions \citep{drton2008binary}. Furthermore, it can be shown that the dual global Markov property is equivalent to the connected set Markov property, that is satisfied if, for every $A \subseteq V$ with connected components $A_1,\dots,A_r$, it holds that $X_{A_1}{\indep} \cdots {\indep} X_{A_r}$ \citep[see, among others,][]{drton2008binary,Roverato_2017}.

\section{A flexible specification of a multivariate Pareto distribution}
\label{sec:tre}
We now introduce a parametrization of a multivariate distribution with GP margins, with one parameter for each non-empty subset of variables, which, similarly to \citet{arnold1983} and \citet{Su_Furman_2017}, is defined through the survival function.
\begin{definition}
\label{def:distrib}
Let $\theta^V = (\theta_D^V \, , \, \emptyset \neq D \subseteq V)$ be a vector indexed by the non-empty subsets of $V=\{1,\dots,p\}$, whose components are non-negative and satisfy the property that for every $j \in V$ there exists at least one strictly positive $\theta_D^V$ for which $j \in D$. Furthermore, let $\lambda_V = (\lambda_j,\, j \in V)$ be a vector of positive (scale) parameters. We say that the random vector $X_V=(X_j,\, j \in V)$ follows a Multivariate Pareto (MP) distribution with parameters $\theta^V$ and $\lambda_V$, and write  $X_V \sim \mathrm{MP}(\theta^V,\lambda_V)$, if its joint survival function is given by
\begin{equation}
\bar F(x_V) = \prod_{\emptyset \neq D \subseteq V} \left( 1 + \sum_{j \in D} \frac{x_j}{\lambda_j} \right)^{-\theta_D^V}\qquad\mbox{for } x_V\geq 0.
\label{eq:in}
\end{equation}
\end{definition}
The MP distribution generalizes other existing distributions previously introduced in the literature. Specifically, it generalizes the proposals of \citet{arnold1983} and \citet{Su_Furman_2017}. More details are given in the Supplementary material. Furthermore, the MP distribution can be obtained in the bivariate case as a special case of the construction proposed in \citet{lescart2026}, who also outline a multivariate extension. Moreover, \citet{su2017multiple} and \citet{mohammed2026} study more general multivariate distributions that include the MP distribution as a special case. However, of particular interest here is the connection of the MP distribution with the Gamma-convolution approach of \citet{bacro2025}. Indeed, in Algorithm~\ref{alg:gener} we provide a specific version of the stochastic construction procedure of \citet{bacro2025}, which we show in Appendix~\ref{app:bacro} to generate MP random vectors. In this way, we obtain two results. Firstly, we provide a procedure to simulate MP random vectors, and secondly, we formally establish that \eqref{eq:in} is a well-defined survival function.

\begin{algorithm}[b]
\caption{Procedure to construct $\mathrm{MP}$ random variates}
\label{alg:gener}
\begin{algorithmic}
\setlength{\baselineskip}{0.8\baselineskip}
\State \textbf{Input:} $V=\{1,\dots,p\}$, $\theta^V$, $\lambda_V$
\ForAll{$\emptyset\neq D\subseteq V$}
    \If{$\theta_D^V=0$}
        \State Set $G_D=0$
    \Else
        \State Let $G_D \sim \mathrm{Gamma}(\theta_D^V,1)$
    \EndIf
\EndFor

\ForAll{$j\in V$}
    \State Set $L_j = \sum_{D\subseteq V\setminus\{j\}} G_{D\cup\{j\}}$
    \State Let $E_j \sim \mathrm{Exp}(1)$
    \State Set $X_j = \lambda_j E_j/L_j$
\EndFor
\State \Return $X_V=(X_j,\, j \in V)$
\end{algorithmic}
\end{algorithm}

Consider the vector $\theta^V = (\theta_D^V \, , \, \emptyset \neq D \subseteq V)$, as in Definition~\ref{def:distrib}, and a non-empty set $A \subseteq V$. Then, we let $\theta^A=(\theta^A_D \, , \, \emptyset \neq D \subseteq A)$ be the vector with entries 
\begin{equation}
    \theta_D^A = \sum_{D' \subseteq V \setminus A} \theta^V_{D \cup D'}.
\label{eq:part}
\end{equation}
In the following, to simplify the notation, we may omit the superscript when it is equal to $V$ so that, for instance, $\theta=\theta^V$ and  $\theta_D=\theta_D^V$; furthermore, we will remove the brackets from sub- and super-scripts to write, for example, $\theta_i^{ij}$ instead of $\theta_{\{i\}}^{\{i,j\}}$. 
\begin{example}
\label{ex:param}
    If $V=\{1,2,3\}$ and $A=\{1,2\}$ then $\theta^A=\theta^{12}=(\theta_{1}^{12},\theta_{2}^{12},\theta_{12}^{12})$, where $\theta_{1}^{12}=\theta_1+\theta_{13}$, $\theta_{2}^{12}=\theta_2+\theta_{23}$ and $\theta_{12}^{12}=\theta_{12}+\theta_{123}$. On the other hand, for $A=\{1\}$, $\theta^A=\theta^{1}=(\theta_1^1)$, where $\theta_1^1=\theta_1+\theta_{12}+\theta_{13}+\theta_{123}$.
\end{example}

We now show that the MP distribution is closed under marginalization.
\begin{proposition}
\label{prop:closure}
    Let $X_V\sim\emph{MP}(\theta^V,\lambda_V)$, where $V=\{1,\dots,p\}$, then, for every non-empty $A \subseteq V$ the survival function of $X_A$ is given by
    \begin{equation}
        \bar F (x_A) = \prod_{\emptyset \neq D \subseteq A} \left( 1+ \sum_{j \in D} \frac{x_j}{\lambda_j} \right)^{-\theta_D^{A}}\qquad\mbox{for } x_A\geq 0,
    \label{eq:marg}
    \end{equation}
    so that $X_A \sim \mathrm{MP}(\theta^{A},\lambda_A)$ where $\theta^A$ is obtained from \eqref{eq:part} and $\lambda_A = (\lambda_j,\, j \in A)$.
\end{proposition}
\begin{proof}
    See Appendix~\ref{app:marg}.
\end{proof}
It follows from Proposition~\ref{prop:closure} that, for every $\emptyset \neq A \subseteq V$, equation~\eqref{eq:part} provides a way to compute the parameter $\theta^A$ of the marginal distribution of $X_A$. Note that, as shown in Example~\ref{ex:param}, if $|A|=1$, say $A=\{j\}$, then $\theta^A=\theta^j$ is a scalar and, more concretely, $\theta^j=\theta_j^j=\sum_{D' \subseteq V \setminus \{j\}} \theta_{D' \cup \{j\}}$. Hence, the survival function of $X_j$ is $\bar F(x_j) = (1 + x_j/\lambda_j)^{-\theta^j}$, that is, the distribution of $X_j$ is $\mathrm{GP}(1/\theta^j,\lambda_j/\theta^j)$, corresponding to a Pareto II distribution with shape parameter $\theta^j$ and scale parameter $\lambda_j$. It is also worth noticing  that the condition required in Definition~\ref{def:distrib}, that for every $j\in V$ there exists a $D\subseteq V$ containing $j$ such that $\theta^V_D>0$, is equivalent to the condition that $\theta^j>0$ for every $j\in V$. This guarantees that all the univariate marginal distributions, and thus the joint distribution, are well-defined.   

A random vector $Y_V\sim \mathrm{MP}(\theta^V , \lambda_V)$ can be normalized as $X_V =(Y_j / \lambda_j,\, j \in V)$ to obtain an MP-distributed random vector with parameters $\theta^V$ and $\lambda_j=1$ for every $j \in V$. This operation does not affect the independence relationships between the variables, and for this reason, in the following, we can restrict the attention to normalized vectors and simply write $X_V\sim\mathrm{MP}(\theta^V)$.

\section{Graphical models for the MP distribution}
\label{sec:graf}

The parameterization of the MP distribution introduced in the previous section is especially suited to deal with marginal independence relationships between variables. In this section, we provide a theory of bi-directed graphical models for the MP distribution and show that, in addition to the marginal independence relationships characterizing the model, the graph also encodes certain conditional independence relationships of specific interest in the analysis of heavy-tailed phenomena such as in extreme value analysis.    

To associate  the MP distribution with a graph, we first need to provide a rule to identify independence relationships. 
\begin{proposition}
\label{prop:ind}
    For a random vector $X_V\sim\emph{MP}(\theta^V)$, let $A,B \subset V$ be non-empty sets with $A \cap B = \emptyset$. The following statements are equivalent,
    \begin{enumerate}
        \item[(i)] $X_A \indep X_B$,
        \item[(ii)] $\theta_D^V=0$ for each $D \subseteq V$ such that $D \cap A \neq \emptyset$ and $D \cap B \neq \emptyset$,
        \item[(iii)] $\theta_{ij}^{ij}=0$ for each $i \in A, j \in B$.
    \end{enumerate}
\end{proposition}
\begin{proof}
    See Appendix~\ref{app:dep}.

\end{proof}
Note that the vanishing parameters required for independence by Proposition~\ref{prop:ind} imply that, in the Gamma-convolution representation of Algorithm~\ref{alg:gener}, independence of $X_A$ and $X_B$ corresponds to the absence of common Gamma-distributed components in the denominators of every pair of  variables $X_i$ and $X_j$ with $i\in A$ and $j\in B$. This specific dependence structure allows us to associate a bi-directed graph to an MP distribution, so as to obtain a graphical model of marginal independence. 
\begin{proposition}
\label{prop:grap}
    Let $X_V\sim \mathrm{MP}(\theta^V)$ and let $\mathcal{G}=(V,E)$ be a bi-directed graph. Then the distribution of $X_V$ is pairwise dual Markov with respect to $\mathcal{G}$ if and only if $\theta_{ij}^{ij}=0$ for each $\{i,j\}\notin E$, or, equivalently, if $\theta_D^V = 0$ for every $D\subseteq V$ that is not complete in $\mathcal{G}$. Furthermore, for the $\emph{MP}$ distribution the pairwise dual Markov property implies the global dual Markov property, so that the two properties are equivalent. 
\end{proposition}
\begin{proof}
    See Appendix~\ref{app:grap}.

\end{proof}
Because of the equivalence of the pairwise and global dual Markov properties, in the following we do not need to distinguish between the two cases and, thus, we will simply say that $X_V$ is dual Markov with respect to $\mathcal{G}$.
\begin{figure}[b!]
    \centering
    \begin{tikzpicture}[
        obs/.style={
            circle,
            draw=black,
            fill=gray!25,
            line width=0.5pt,
            minimum size=7mm,
            inner sep=0pt,
            font=\small
        },
        edge/.style={
            <->,
            draw=black,
            line width=0.6pt,
            >=stealth
        }
    ]
    \node[obs] (X1) at (0,1.1) {$X_1$};
    \node[obs] (X3) at (1.1,0) {$X_3$};
    \node[obs] (X2) at (-1.1,0) {$X_2$};
    \node[obs] (X4) at (0,-1.1) {$X_4$};
    \draw[edge] (X1) -- (X3);
    \draw[edge] (X1) -- (X2);
    \draw[edge] (X2) -- (X4);
    \draw[edge] (X3) -- (X4);
    \end{tikzpicture}
    \caption{Example of bi-directed graph $\mathcal{G}=(V,E)$, where $V=\{1,2,3,4\}$ and $E=\{\{1,2\},\{1,3\},\{2,4\},\{3,4\}\}$.}
    \label{fig:grafbi}
\end{figure}
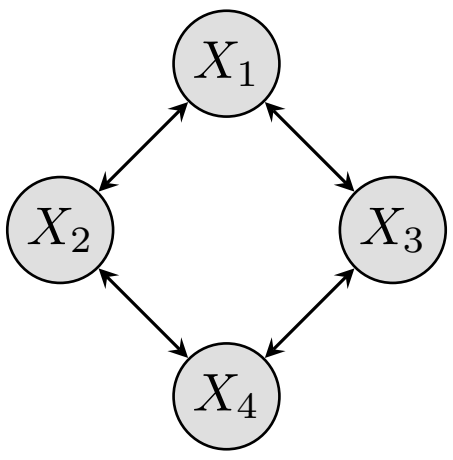
\begin{example}
\label{ex:graf}
    For $V=\{1,2,3,4\}$, if the distribution of $X_V \sim \mathrm{MP}(\theta^V)$ is dual Markov with respect to the bi-directed graph $\mathcal{G}$ of Figure~\ref{fig:grafbi}, then every missing edge implies the marginal independence of the corresponding variables, so that $X_1 \indep X_4$ and $X_2 \indep X_3$. Hence, all the parameters $\theta_{14},\theta_{23},\theta_{123}$, $\theta_{124},\theta_{134},\theta_{234}$ and $\theta_{1234}$ are equal to zero. The complete subsets of $\mathcal{G}$ are the singletons $\{1\},\{2\},\{3\},\{4\}$ and the pairs $\{1,2\},\{1,3\},\{2,4\},\{3,4\}$, and these sets identify the only entries of $\theta^V$ that are allowed to have a nonzero value. 
\end{example}
The connected set Markov property, which is equivalent to the dual global Markov property, provides a straightforward rule for reading independence relationships from the graph. More concretely, if $A$ and $B$ are two disjoint subsets of $V$ that are disconnected in $\mathcal{G}$, in the sense that no vertex in $A$ is adjacent to any vertex in $B$, then the connected set Markov property implies $X_{A}{\indep} X_{B}$. In turn, marginal independence implies that the joint survival function factorizes into the product of the two marginal survival functions, as follows
\begin{equation}
\label{eq:bifact}
    \bar F (x_{A \cup B}) = \bar F(x_A)\bar F(x_B).
\end{equation}
This property of graphical models of marginal independence admits a useful generalization when $X_V$ follows an MP distribution.
\begin{proposition}
\label{prop:separator}
    Let $X_V \sim \mathrm{MP}(\theta^V)$ be dual Markov with respect to $\mathcal{G}$ and let $A,B\subset V$ be non-empty sets such that no edge of $\mathcal{G}$ joins $A\setminus B$ to $B\setminus A$. Then the distribution of $X_{A \cup B}\sim\mathrm{MP}(\theta^{A \cup B})$ is such that $\theta_D^{A \cup B}=0$ for every non-empty $D \subseteq A \cup B$ with both $D \not\subseteq A$ and $D \not\subseteq B$ and, furthermore, 
    \begin{enumerate}
        \item[(i)] if $D \subseteq A$ with $D \not\subseteq A \cap  B$ then $\theta_D^{A \cup B} = \theta_D^A$,
        \item[(ii)] if $D \subseteq B$ with $D \not\subseteq A \cap  B$ then $\theta_D^{A \cup B} = \theta_D^B$,
        \item[(iii)] if $A \cap B \neq \emptyset$ and $D \subseteq A \cap B$ then $\theta_D^{A \cup B}=\theta_D^A + \theta_D^B-\theta_D^{A \cap B}$,
    \end{enumerate}
    where $\theta^{A},\theta^{B}$ and $\theta^{A \cap B}$ are computed from \eqref{eq:part}. Furthermore, the joint survival function $\bar F(x_{A \cup B})$ factorizes as
    \begin{equation}
    \label{eq:factors}
        \bar F(x_{A \cup B}) = \frac{ \bar F (x_A) \bar F (x_B)}{ \bar F (x_{A \cap B})},
    \end{equation}
    where if $A \cap B = \emptyset$ we set $\bar F(x_{A \cap B})=1$, thereby recovering \eqref{eq:bifact}.
\end{proposition}
\begin{proof}
    See Appendix~\ref{app:factor}.

\end{proof}
It is worth noting that the sets $A$ and $B$ satisfying the conditions of Proposition~\ref{prop:separator} can be easily constructed: simply start with any two disconnected sets of vertices and add the same set of additional vertices to both. This simple construction makes it clear that the preceding proposition has wide applicability, as formalized in the following corollary.
\begin{corollary}
\label{cor:sconn}
    Let $X_V \sim \mathrm{MP}(\theta^V)$ be dual Markov with respect to $\mathcal{G}$ and let $A',B' \subset V$ be disjoint and non-empty, with no edge joining $A'$ to $B'$. Then, for every $Q \subseteq V \setminus (A' \cup B')$, the sets $A=A' \cup Q$ and $B=B'\cup Q$ satisfy the conditions of Proposition~\ref{prop:separator}, with $A \cap B = Q$.
\end{corollary}
\begin{proof}
    See Appendix~\ref{app:corscon}.
\end{proof}
The connected set Markov property associates each pair of disconnected sets with an independence relationship and, consequently, with a factorization of the survival function of the form (\ref{eq:bifact}). Proposition~\ref{prop:separator} and Corollary~\ref{cor:sconn} establish that the survival function admits additional factorizations of the form (\ref{eq:factors}), beyond those directly implied by the connected set Markov property. We now show that these factorizations correspond to certain conditional independence relationships.
\begin{proposition}
\label{prop:rel}
    Under the conditions of Proposition~\ref{prop:separator}, for every $x_{A \cup B}\geq 0$ it holds that
    \begin{equation}
    \label{eq:prob}
    \begin{aligned}
        &\bar F(x_{(A\setminus B)\cup (B\setminus A)} \mid X_{A\cap B}>x_{A \cap B})\\
        &\quad = \bar F(x_{A\setminus B} \mid X_{A\cap B}>x_{A \cap B})\,
        \bar F(x_{B\setminus A} \mid X_{A\cap B}>x_{A \cap B}),
    \end{aligned}
    \end{equation}
    and, therefore,
    \begin{equation}
    \label{eq:mid}
        X_{A\setminus B} \indep X_{B\setminus A}\mid \{X_{A \cap B} > x_{A \cap B}\}.
    \end{equation}
\end{proposition}
\begin{proof}
    See Appendix~\ref{app:rel}.

\end{proof}
We remark that the conditional independence (\ref{eq:mid}) is satisfied for every $x_{A \cup B}\geq 0$ and that setting some values of $x_{A \cup B}$ to zero is equivalent to marginalizing the corresponding variables. For example, stating that $X_{A\setminus B}{\indep} X_{B\setminus A}|\{X_{A \cap B} > 0\}$ is, in fact, the same as stating the marginal independence $X_{A\setminus B}{\indep} X_{B\setminus A}$.
Similarly to Proposition~\ref{prop:separator}, also Proposition~\ref{prop:rel} can be reformulated to emphasize how any pair of disconnected sets can be enlarged to identify a number of conditional independence relationships. 
\begin{corollary}
\label{theo:indep}
    Under the conditions of Corollary~\ref{cor:sconn}, for every $x_{Q}\geq 0$ it holds that
    \begin{equation}
    \label{eq:eqq}
        X_{A'} \indep X_{B'} \mid \{X_{Q} > x_{Q}\}.
    \end{equation}
\end{corollary}
\begin{proof}
    See Appendix~\ref{app:theorem}.

\end{proof}
\begin{example}[Continuation of Example~\ref{ex:graf}] The sets  $A'=\{1\}$ and $B'=\{4\}$ are disconnected in the graph of Figure~\ref{fig:grafbi}. Hence,  it follows from Corollary~\ref{theo:indep} that $X_1{\indep}X_4| \{X_Q > x_Q\}$ for every subset $Q\subseteq V \setminus\{1,4\}$. More specifically, for $Q=\emptyset$ we obtain  $X_1{\indep}X_4$ whereas if $Q=\{2\}$ then $X_1{\indep} X_4|\{X_2 > x_2\}$, if $Q=\{3\}$ then $X_1{\indep} X_4|\{X_3 > x_3\}$, and, finally, for $Q=\{2,3\}$ we get $X_1 \indep X_4 \mid \{X_2 > x_2, X_3 > x_3\}$. All these conditional independence relationships are satisfied for every $x_2\geq 0$ and $x_3\geq 0$. Note also that, for example, $X_1{\indep}X_4$ is equivalent both to $X_1{\indep} X_4|\{X_3>0\}$ and  to $X_1 \indep X_4 \mid \{X_2 >0, X_3 >0\}$, whereas $X_1{\indep} X_4|\{X_3 > x_3\}$ is equivalent to $X_1 \indep X_4 \mid \{X_2 >0, X_3 > x_3\}$.
\end{example}

It is useful to make a connection between undirected graphical models and bi-directed graphical models for MP distributions; to this aim we state the following. 
\begin{corollary}
\label{cor:undir}
    Let $X_V \sim \mathrm{MP}(\theta^V)$ be dual Markov with respect to the graph $\mathcal{G}$ and let $A$, $B$ and $S$ be non-empty, pairwise disjoint subsets of $V$ such that $S$ separates $A$ from $B$ in $\mathcal{G}$. Then, for every $x_S\geq0$,
    \begin{equation}
    \label{eq:sepmid}
        X_{A}{\indep}X_{B} \mid \{X_{S} > x_{S}\}.
    \end{equation}
\end{corollary}
\begin{proof}
    See Appendix~\ref{app:undir}.
\end{proof}

The distribution of a random vector $X_V$ is  globally Markov  with respect to an undirected graph if for every separation, as stated in Corollary~\ref{cor:undir}, it holds that  $X_{A}{\indep}X_{B}|(X_{S}=x_{S})$.  The latter should be compared with (\ref{eq:sepmid}) where the conditioning set is $\{X_{S} > x_{S}\}$ that is 
truly different from the condition $(X_{S}=x_{S})$. This is a consequence of the fact that the conditional independence (\ref{eq:sepmid}) is implied by the factorization of the survival function, whereas the conditional independence relationships of undirected graphical models are implied by a similar factorization of  the probability density function, or probability mass function in the discrete case. On the other hand, independence relationships of the form $ X_{A}{\indep}X_{B}| \{X_{S}\leq x_{S}\}$ are implied by the factorization of the cumulative distribution function, as shown in \citet{JMLR:v12:huang11a}. We also note that, unlike undirected graphical models, where conditional independence relationships are characterized by graph separation, in bi-directed graphical models for MP distributions, graph separation represents only a special case of the more general framework established in Corollary~\ref{theo:indep}.

If $X_V \sim \mathrm{MP}(\theta^V)$, then equation (\ref{eq:part}) shows how to obtain the parameter $\theta^A$ of $X_A$ from  $\theta^V$.
Proposition~\ref{prop:separator} and Corollary~\ref{cor:sconn} also deal with parametric collapsibility and show how the independence relationships implied by disconnected sets allow one to recover certain parameters of a larger model from those of specific marginal distributions. In this perspective, a bi-directed graph is fully identified by the collection of its cliques, $C_1,\dots,C_r$ and in the following we provide a procedure to recover $\theta^V$ from the collection of parameters of the clique marginals, thereby showing that the clique marginals fully identify the joint distribution. This result will be exploited in a forthcoming section devoted to model fitting, to justify the application of a specific composite likelihood approach based on the cliques of the graph.
\begin{theorem}
\label{prop:marcomp}
    Let $X_V \sim \mathrm{MP}(\theta^V)$ be dual Markov with respect to $\mathcal{G}$ and let $C_1,\dots,C_r$ be the cliques of $\mathcal{G}$. Then $\theta^V$ can be computed from the collection of parameters $\theta^{C_i}$ for $i=1,\dots,r$ as follows. For every $\emptyset \neq D \subseteq V$ we set $\psi_D=0$ if $D$ is not complete in $\mathcal{G}$ or, else if $D$ is complete
    \begin{equation}
    \label{eq:psi}
        \psi_D = \sum_{D'\subseteq C \setminus D}\theta_{D \cup D'}^C,
    \end{equation}
    where $C$ is any of the cliques of $\mathcal{G}$ such that $D \subseteq C$. Then, it holds that for every $\emptyset \neq D \subseteq V$
    \begin{equation}
    \label{eq:psid}
        \theta_D^V = \sum_{D'\subseteq V \setminus D} (-1)^{\vert{}D'\vert{}} \psi_{D \cup D'}.
    \end{equation}
\end{theorem}
\begin{proof}
    See Appendix~\ref{app:marcomp}.
\end{proof}

\section{Graphical models for extreme values}
\label{sec:ext}
As discussed previously, one of the main motivations for considering the $\mathrm{MP}$ distribution is the analysis of extreme values. In this section, we discuss the asymptotic implications of our model and its associated graph.

\subsection{Measures for multivariate extremes}
The joint behavior of random variables can be characterized through their asymptotic dependence structure. Pairs of random variables can be asymptotically dependent (AD), when extreme events tend to occur together, or asymptotically independent (AI), when joint extremes become increasingly rare. A standard measure of extremal dependence between two variables $X_i$ and $X_j$ is 
\begin{equation}
\label{eq:chi}
    \chi_{ij}(u) = \frac{\mbox{Pr}\left(F_i(X_i) >u, F_j(X_j)  > u\right)}{1-u},
\end{equation}
for $u \in (0,1)$, where $F_i$ denotes the cdf of $X_i$. The limit $\chi_{ij} = \lim_{u \to 1} \chi_{ij}(u)$ \citep{sibuya1960bivariate}, if it exists, is called (upper) tail dependence coefficient and characterizes the extremal dependence: $\chi_{ij} > 0$ corresponds to AD variables, while $\chi_{ij} = 0$ corresponds to AI variables. Independent variables are AI, whereas dependent variables may be either AD or AI. If every pair is AD, a graph representing marginal independence must be complete. When AI pairs are present, the independence graph distinguishes marginal independence from dependence at finite thresholds.

When asymptotic independence is present, one useful quantity to measure the residual dependence at sub-asymptotic levels is the residual tail dependence coefficient \citep{ledford1996modelling}, which is defined by the following asymptotic expansion of the joint tail (provided it exists): 
\begin{equation}
\label{eq:eta_coeff}
\Pr(F_i (X_i ) > u, F_j (X_j ) > u) \sim \mathcal{L}_{ij}\left\{(1- u)^{-1} \right\}(1 - u)^{1/\eta_{{ij}}}\qquad  \mbox{as } u\rightarrow 1^{-},    
\end{equation}
where $\mathcal{L}_{ij}(\cdot)$ is a function slowly varying at $\infty$, i.e., $\mathcal{L}_{{ij}}(tx)/\mathcal{L}_{{ij}}(x) \rightarrow 1$ as $x \rightarrow \infty$ for all $t > 0$, and $ g(x) \sim h(x)$ as $x \rightarrow x_0$ means that, for $h$ non-zero in a neighbourhood of $x_0$, $g(x)/h(x) \rightarrow 1$ as $x \rightarrow x_0$. The coefficient $\eta_{ij} \in (0,1]$ in \eqref{eq:eta_coeff} characterizes the decay rate of the bivariate exceedance probability relative to the univariate survival function. In this respect, there exists {positive extremal association} if $\eta_{ij} \in (1/2,1]$, indicating an excess of joint extremes relative to independence, {negative extremal association} if $\eta_{ij} \in (0,1/2)$, meaning a deficit of joint extremes and \textit{near independence} if $\eta_{ij} = 1/2$, implying the same asymptotic rate as independence. In particular, we have $\chi_{ij}>0$ if both $\eta_{ij}=1$ and $\mathcal{L}_{ij}(x)$ has a positive limit for $x \to \infty$.

\subsection{Asymptotic behavior in MP}
We want to explore how our graphical framework can be exploited for multivariate extremes, highlighting which features can be effectively captured by the model and which constraints it imposes. The graphical specification of the $\mathrm{MP}$ distribution allows us to distinguish between variables that are marginally independent and variables that can exhibit an association, at least over finite thresholds. 

We first investigate how our model captures asymptotic dependence and independence, and how specific parameter configurations induce asymptotic and sub-asymptotic dependence regimes. We recall that in our modeling framework, for a pair $(X_i,X_j)$ we have $ \bar F(x_i,x_j)=(1+x_i)^{-\theta^{ij}_{i}}(1+x_j)^{-\theta^{ij}_{j}}(1+x_i+x_j)^{-\theta^{ij}_{ij}}$, and that $X_i \sim \mathrm{GP}(1/\theta^i,1/\theta^i)$, $X_j \sim \mathrm{GP}(1/\theta^j,1/\theta^j)$ where $\theta^i=\theta^{ij}_{i}+\theta^{ij}_{ij}$ and $\theta^j=\theta^{ij}_{j}+\theta^{ij}_{ij}$. Thus, we derive closed-form expressions for the extremal measures.
\begin{proposition}
\label{prop:ext}
    Let $X_V \sim \mathrm{MP}(\theta^V)$. Then, for a pair $(X_i,X_j)$ the following statements hold,
    \begin{enumerate}
    \item[(i)] the finite-threshold tail dependence measure in \eqref{eq:chi} is
        \begin{equation}
        \label{eq:chiu}
            \chi_{ij}(u) = (1-u)^{\theta_i^{ij}/\theta^i + \theta_j^{ij}/\theta^j-1}\left[ (1-u)^{-1/\theta^i}+ (1-u)^{-1/\theta^j}-1 \right]^{-\theta_{ij}^{ij}},
        \end{equation}
    \item[(ii)] the tail dependence coefficient is $\chi_{ij}=2^{-\theta_{ij}^{ij}}$ if $\theta^{j}=\theta^{i}=\theta_{ij}^{ij}$, while it is zero otherwise,
    \item[(iii)] the residual tail dependence coefficient is
        \begin{equation}
        \eta_{ij} = \bigg(2-\frac{\theta_{ij}^{ij}}{\max\{\theta^i,\theta^j\}}\bigg)^{-1}.
        \label{eq:eta}
        \end{equation}
        
    \end{enumerate}
\end{proposition}
\begin{proof}
    See Appendix~\ref{app:eta}.
    
\end{proof}
We note that  $\eta_{ij}$ lies in the range $[1/2,1]$, since $0\le \theta_{ij}^{ij}\le \min\{\theta^i,\theta^j\}$. The coefficient $\eta_{ij}$ is equal to $1/2$ if and only if $\theta_{ij}^{ij}=0$, so by Proposition~\ref{prop:ind} when $X_i$ and $X_j$ are independent. Then, for the $\mathrm{MP}$ distribution, the near independence regime coincides with  marginal independence. The MP distribution is particularly well suited to modeling AI pairs. The AD case is more restrictive: it requires $\theta_{ij}^{ij}=\theta^i=\theta^j$, equivalently $\eta_{ij}=1$. Thus, unequal marginal tail-shape parameters force AI within this family. Different scale parameters alone do not prevent AD. Results similar to Proposition~\ref{prop:ext} are obtained by \citet{lescart2026} and \citet{mohammed2026} for their models.

\begin{figure}
    \centering
    \begin{tikzpicture}[
        obs/.style={
            circle,
            draw=black,
            fill=gray!25,
            line width=0.5pt,
            minimum size=7mm,
            inner sep=0pt,
            font=\small
        },
        ad/.style={
            <->,
            draw={rgb,255:red,163;green,31;blue,52},
            line width=0.6pt,
            >=stealth
        },
        ai/.style={
            ad,
            dashed,
            draw=black
        }
    ]
    \node[obs] (X1) at (-0.8,  0.0) {$X_1$};
    \node[obs] (X2) at ( 0.8,  0.0) {$X_2$};
    \node[obs] (X3) at ( 0.0,  1.3) {$X_3$};
    \node[obs] (X4) at (-1.8,  1.1) {$X_4$};
    \node[obs] (X5) at ( 1.8,  1.1) {$X_5$};
    \draw[ad] (X1) -- (X2);
    \draw[ad] (X1) -- (X3);
    \draw[ad] (X2) -- (X3);
    \draw[ai] (X4) -- (X1);
    \draw[ai] (X4) -- (X2);
    \draw[ai] (X4) -- (X3);
    \draw[ai] (X5) -- (X1);
    \draw[ai] (X5) -- (X2);
    \draw[ai] (X5) -- (X3);
    \end{tikzpicture}
    \caption{Example of a bi-directed graph $\mathcal{G}=(V,E)$, where $V=\{1,\dots,5\}$, $E^{\mathrm{AD}}=\{\{1,2\},\allowbreak\{1,3\},\allowbreak\{2,3\}\}$ (solid red edges) and $E^{\mathrm{AI}}=\{\{1,4\},\allowbreak\{2,4\},\allowbreak\{3,4\},\allowbreak\{1,5\},\allowbreak\{2,5\},\allowbreak\{3,5\}\}$ (dashed black edges).}
    \label{fig:adai}
\end{figure}
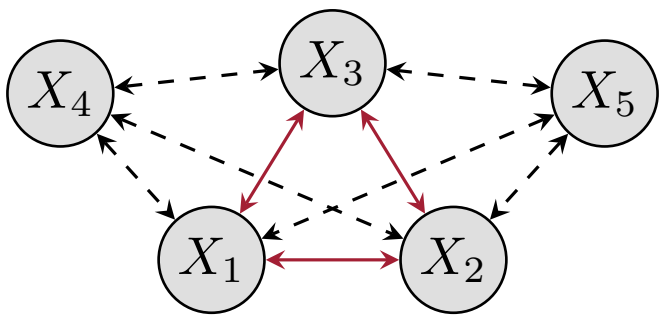

For a subvector $X_A$ with $A \subseteq V$ such that $|A|>2$, the next Corollary sets the conditions on the parameters in $\theta^V$ for which all the pairs $(X_i,X_j)$ with $i,j\in A$ are AD.
\begin{corollary}
\label{prop:ad}
    Let $X_V\sim\emph{MP}(\theta^V)$. For a subset $A \subseteq V$ with $|A|\geq2$, the following statements are equivalent.
    \begin{enumerate}
        \item[(i)] For every pair of distinct $i,j \in A$, $\chi_{ij}>0$ or, equivalently, $\eta_{ij}=1$,
        \item[(ii)] $\theta_D^A=0$ for each $\emptyset \neq D \subset A$,
        \item[(iii)] $\theta^i=\theta_A^A$ for each $i \in A$.
    \end{enumerate}
\end{corollary}
\begin{proof}
    See Appendix~\ref{app:propad}.
    
\end{proof} 
We can partition the edge set $E$ into two sets: $E^{\mathrm{AD}}$, for which each edge corresponds to a pair of AD random variables, and $E^{\mathrm{AI}}$, for which each edge corresponds to a pair of AI random variables. Clearly, it holds that $E = E^{\mathrm{AD}} \cup E^{\mathrm{AI}}$. We define the subgraph corresponding to AD as $\mathcal{G}^{\mathrm{AD}} = (V, E^{\mathrm{AD}})$. This partition of the edges is useful for stating the following proposition.
\begin{proposition}
\label{cor:ad}
    Let $X_V \sim \mathrm{MP}(\theta^V)$ be dual Markov with respect to $\mathcal{G}=(V,E)$, with $E = E^{\mathrm{AD}}\cup E^{\mathrm{AI}}$. For the boundary identity below, assume additionally that $E=\{\{i,j\}:i\neq j,\ \theta_{ij}^{ij}>0\}$. Then every connected component of $\mathcal{G}^{\mathrm{AD}}$ is complete. Furthermore, if $D \subseteq V$ is a connected component of $\mathcal{G}^{\mathrm{AD}}$, then $\mathrm{bd}_{\mathcal{G}}(D)=\mathrm{bd}_{\mathcal{G}}(\{j\}) \setminus D$ for each $j \in D$.
\end{proposition}
\begin{proof}
    See Appendix~\ref{app:corad}.
    
\end{proof}
This proposition highlights two features of the $\mathrm{MP}$ distribution. First, AD variables are grouped into distinct complete components. Second, the variables in a component share the same AI associations with the rest of the graph, so that these components are not necessarily isolated. We illustrate these two features in the following example.
\begin{example}
    For $V=\{1,\dots,5\}$, let $X_V\sim\mathrm{MP}(\theta^V)$ be dual Markov with respect to the bi-directed graph in Figure~\ref{fig:adai}, with edges in $E^{\mathrm{AD}}$ drawn in solid red and those in $E^{\mathrm{AI}}$ in dashed black. We consider also the assumption of Proposition~\ref{cor:ad}. The only non-trivial connected component of $\mathcal{G}^{\mathrm{AD}}$ is $\{1,2,3\}$, which is complete, and its boundary $\{4,5\}$ coincides with $\mathrm{bd}_{\mathcal{G}}(\{j\})\setminus\{1,2,3\}$ for $j=1,2,3$. Moreover, $X_4$ and $X_5$ are AI with each variable of $(X_1,X_2,X_3)$, while it holds that $X_4 \indep X_5$. Hence, the bi-directed graph identifies a model characterized by a pair that is marginally independent and a group of three AD variables. The saturated model on five variables has $31$ parameters. The independence between $X_4$ and $X_5$ sets to zero the $8$ parameters $\theta_D$ where $\{4,5\}\subseteq D$. The AD in the group $(X_1,X_2,X_3)$ sets to zero $18$ additional parameters, so that $\theta_4$, $\theta_5$, $\theta_{123}$, $\theta_{1234}$ and $\theta_{1235}$ are the only parameters not constrained to zero.
\end{example}
Hybrid dependence structures can also be analyzed through the conditional representation in \eqref{eq:prob}, since it provides a closed-form expression for the joint survival function of a subset of variables conditional on another subset exceeding a given threshold. Moreover, Corollary~\ref{theo:indep} has strong implications in multivariate extremes. Indeed, two independent variables remain independent after conditioning on threshold exceedances of the other variables, so that the independence structure is preserved when we restrict to the joint tail.

In the previous propositions we explored conditions for asymptotic behaviors. In particular, two variables $X_i$ and $X_j$ can be AD within the MP family only if their marginal tail-shape parameters coincide. Applying the model after marginal standardization, for example to $\mathrm{GP}(1,1)$ margins, avoids ruling out AD solely because the original margins have different shapes. Standardization itself does not change the AD or AI classification; it changes the scale on which the restricted MP family is fitted. However, with standardized data, for every AD pair it holds that $\chi_{ij}=1/2$, and quantities such as conditional probabilities are obtained on this scale. Furthermore, fixing the marginal distributions to a common distribution imposes constraints on $\theta^V$. Coherence is required among the residual tail dependence coefficients of the same variable, which is related to a transitivity property, as in Proposition~\ref{cor:ad}. Nevertheless, fixing the marginal parameters remains a useful modeling choice when the main aim is to discriminate the asymptotic relationships.

\section{Inference and model selection}
\label{sec:inf}
In this section, we discuss how to estimate the parameters of the $\mathrm{MP}$ distribution and how to quantify the uncertainty associated with these estimates.

We exploit likelihood-based methods for parameter estimation. To this end, we first derive closed-form expressions for the density function, since the model is specified through the survival function in \eqref{eq:in}.
\begin{proposition}
\label{prop:density}
    For $X_V\sim\mathrm{MP}(\theta^V)$, let $\mathcal P(V)$ denote the set of partitions of $V$ into non-empty blocks. The joint density on $x_V>0$ is
    \begin{equation}
    \label{eq:densfaa}
        f(x_V) = \bar F(x_V) \sum_{\pi\in\mathcal{P}(V)} \prod_{B\in\pi}\left[ (|B|-1)!\sum_{D' \subseteq V\setminus B}  \frac{\theta^V_{B\cup D'}} {\big(1+\sum_{j\in B\cup D'}x_j\big)^{|B|}}\right].
    \end{equation}
\end{proposition}
\begin{proof}
    See Appendix~\ref{app:density}.
\end{proof}
This derivation of the density follows from the Faà di Bruno formula \citep{hardy2006}, writing the survival function in an exponential form. Similar representations appear in the study of the density of max-stable distributions \citep{bienvenue2017, castruccio2016}. It is interesting to note that in \eqref{eq:densfaa} the numerators in the sum over $D'$ are the parameters referred to the subsets that contain $B$. Therefore, if all these parameters are zero, the corresponding term is zero, and the partitions in which $B$ is a block do not affect the density. For example, considering the pair $B=\{i,j\}$, this means that there are no positive parameters associated with a subset that involves both variables, and so the two variables are independent.

In our experiments, we maximize the likelihood numerically under the constraints $\theta^V\geq0$ and $\theta^j>0$ for every $j\in V$ through the function \texttt{nlminb} in \texttt{R} \citep{gay1990}. Estimation based on the full likelihood may be computationally demanding when $p$ is large, since \eqref{eq:densfaa} involves all the possible partitions of the variables. Even if some edges are not present in the graph, the number of partitions to consider can remain high. Starting from Theorem~\ref{prop:marcomp}, we propose an alternative method based on a composite likelihood built on the $r$ cliques $C_1,\dots,C_r$ of the graph $\mathcal{G}$. We suppose that we have observed $n$ i.i.d. copies $x_V^{(1)}, \ldots,x_V^{(n)}$ of a $p$-dimensional vector with $\mathrm{MP}(\theta^V)$ distribution. We consider the clique-based composite log-likelihood
\begin{equation}
\label{eq:comp}
    \ell^c_n\big(\theta^V; x^{(1)}_V,\dots,x^{(n)}_V\big) = \sum_{k=1}^{n} \sum_{i=1}^r \log f_{C_i}\big(x^{(k)}_{{C_i}}; \theta^{C_i}\big),
\end{equation}
where, for $i=1,\dots,r$, $f_{C_i}$ is the marginal density of $X_{C_i}$, that is parameterized by $\theta^{C_i}$, which is a linear combination of the parameters in $\theta^V$. The advantage is that the partitions are not computed over $V$, but separately on each clique. 

In this way, the cost per observation is proportional to $N(\mathcal{G})$ for the full likelihood, where $N(\mathcal{G})$ is the number of partitions admitted by the graph, and to $\sum_{i=1}^r N(C_i)\leq rN(C_1)$ for the composite one, where $N(C_i)$ is the Bell number for the clique $C_i$ and $C_1$ is the largest clique. Under standard interior regularity conditions, the full likelihood is asymptotically at least as efficient as the composite likelihood, but the sum over partitions in its density can be much more costly when $p$ grows. It is important to note that both likelihoods identify the parameters. For the full likelihood, each $\theta_D^V$ is the exponent of a different factor of the survival function, so that different values of $\theta^V$ give different distributions. Identifiability of the composite likelihood is based on Theorem~\ref{prop:marcomp} and is discussed in Appendix~\ref{app:clique}. Moreover, the proposed composite likelihood is a useful option, since it is based on the smallest marginal distributions that allow us to identify the parameters. This happens because, for each clique, excluding a variable would not allow the identification of the joint effect of all the variables in the clique. In contrast, \citet{bacro2025} consider only a pairwise composite likelihood, which could suffer from identifiability issues for interactions of order higher than two. \citet{castruccio2016} discuss composite likelihoods based on subsets of more than two variables. Note that to exploit our proposed composite likelihood, it is useful to consider a sparse candidate graph with low-dimensional cliques.

The maximization of the composite likelihood yields a consistent estimator $\hat\theta$ under mild regularity conditions, as in \citet{bacro2025} for the pairwise case. Each clique term is a proper marginal density, so the composite score is unbiased, and consistency follows from the standard theory of composite likelihood \citep{varin2011overview}, while identifiability follows from Appendix~\ref{app:clique}. We can make inference on these estimates exploiting the Godambe information, but several parameters may lie on the boundary of the parameter space. Thus, we exploit a parametric bootstrap approach \citep{davison1997}. For evaluating the variability of the estimates, we generate datasets from the fitted model and estimate again the parameters on each of them. Similarly, when testing hypotheses of the form $\theta_D^V=0$, the null value is on the boundary and, in our composite likelihood case, the likelihood ratio statistic has a non-standard null distribution that cannot be expressed in a simple form \citep{varin2011overview}. Hence, we estimate the model under $H_0:\theta_D^V=0$, obtaining $\hat\theta_0$, and generate datasets from the fitted null model. For each bootstrap sample $b=1,\dots,B$, we refit both models and compute $T_b=2\{\ell_n^c(\hat\theta_b)-\ell_n^c(\hat\theta_{0,b})\}$ on the $b$-th sample, using the same clique components for the null and alternative fits. Then, we use the Monte Carlo approximation $\hat p=\{1+\sum_{b=1}^B\mathbf{1}(T_b\geq T_{\mathrm{obs}})\}/(B+1)$, where $T_{\mathrm{obs}}=2\{\ell_n^c(\hat\theta)-\ell_n^c(\hat\theta_0)\}$ is computed on the observed data.

In multivariate extremes, the tail model is intended to describe observations above high marginal thresholds. We use a censored likelihood that retains partial exceedances as well as simultaneous exceedances of all components. For thresholds $u_V=(u_1,\dots,u_p)$, define $\tilde x_j=\max\{x_j,u_j\}$. For observation $k$, let $J^{(k)}=\{j:x_j^{(k)}>u_j\}$ denote the uncensored components. Values at or below their thresholds contribute only the information that they do not exceed them. The likelihood contribution is the derivative of the joint cdf with respect to the uncensored components \citep{ledford1996modelling}:
\begin{equation}
\label{eq:censur}
    L\big(\theta^V;\tilde x^{(k)}_V\big)=\frac{\partial^{|J^{(k)}|}}{\partial x_{J^{(k)}}}\,\mathrm{Pr}\big(X_{J^{(k)}}\leq x^{(k)}_{J^{(k)}},\,X_{V\setminus J^{(k)}}\leq u_{V\setminus J^{(k)}}\big).
\end{equation}
For the $\mathrm{MP}$ distribution, this contribution can be written explicitly as follows.
\begin{proposition}
\label{prop:censored}
    If $X_V\sim\mathrm{MP}(\theta^V)$, the contribution of an observation $\tilde x^{(k)}_V$ to the censored likelihood is
    \begin{equation}
    \label{eq:cens}
    \begin{split}
        L\big(\theta^V;\tilde x^{(k)}_V\big)={}&\sum_{D \subseteq V \setminus J^{(k)}}(-1)^{|D|}\,\bar F\big(\tilde x^{(k,D)}\big)\\
        &\times\sum_{\pi\in\mathcal P( J^{(k)})}\prod_{B\in\pi}\left[(|B|-1)!\sum_{D' \subseteq V\setminus B}\frac{\theta^V_{B\cup D'}}{\big(1+\sum_{j\in B\cup D'}\tilde x^{(k,D)}_j\big)^{|B|}}\right],
    \end{split}
    \end{equation}
    where $\mathcal P(\emptyset)=\{\emptyset\}$ and an empty product equals one, and $\tilde x^{(k,D)}$ is the point with components $x^{(k)}_j$ for $j\in J^{(k)}$, $u_j$ for $j\in D$, and zero for the other censored variables.
\end{proposition}
\begin{proof}
    See Appendix~\ref{app:censored}.
\end{proof}
For the observations such that all variables exceed their thresholds, $J^{(k)}=V$ and \eqref{eq:cens} reduces to the density. On the other hand, when all the variables are below their thresholds, $J^{(k)}=\emptyset$ and \eqref{eq:cens} is equal to $\mathrm{Pr}(X_V\leq u_V)$. In the composite case, we apply \eqref{eq:cens} to the marginal model of each clique. For this approach, the usual properties of censored and composite likelihoods hold, and we can still evaluate the uncertainty of the estimates with the parametric bootstrap, by censoring each simulated sample in the same way. In this way, the model describes the entire distribution, but for the values below the thresholds we only use the information that they do not exceed them.

\section{Simulation studies and real data application}
\label{sec:results}
In this section, we show how to apply our model, first considering simulated data generated from a known distribution, and then analyzing the real dataset described previously about flight delays in the US. All the computations are performed in \texttt{R} $4.4.1$ on a laptop with an Apple M3
processor and $16$ GB of memory utilizing a single core.
\subsection{Simulation studies}
We study the characteristics of the model through simulations. First, we compare the computational costs of the full and composite likelihoods when the number of variables increases. Then, we check if the estimates recover the true parameters for different sample sizes, evaluating also their uncertainty.

First, we compare the computational cost of the full likelihood and the composite one, in order to establish if the composite presents advantages when $p$ grows. We use a candidate graph with cliques $C_k=\{k,k+1,k+2\}$, for $1\leq k\leq p-2$ and $p>3$. The generating parameters are chosen so that only consecutive pairs $\{j,j+1\}$, for $1\leq j<p$, are dependent; the generating dependence graph is therefore a chain. More specifically, we impose $\theta_D^V = 0.2$ for the singletons and the adjacent pairs, and $\theta_D^V = 0$ for the remaining parameters. For each case we simulate from the $\mathrm{MP}$ distribution $200$ observations, and fit the model in \texttt{R}, with initial values drawn uniformly between $0.15$ and $0.25$, for dimension $p=4,\dots,15$. For some $p$ we report in Table~\ref{tab:comput} the number of partitions for the full likelihood, the cost of a single evaluation of each likelihood, the cost of the entire estimation procedure and the ratio between the two methods.
\begin{table}[b!]
  \centering
  \small
  \caption{Computational cost in seconds of the full and composite likelihood for a chain of $p$ variables with adjacent triplets as candidate cliques.}
  \label{tab:comput}
  \begin{tabular}{rrrrrrr}
    \toprule
    $p$ & Partitions & Eval. full & Eval. comp. & Ratio & Fit full & Fit comp. \\
    \midrule
     4 &    10 & $1.23\times10^{-4}$ & $1.39\times10^{-4}$ & 0.88 &    0.162 &  0.224 \\
     7 &    87 & $5.12\times10^{-4}$ & $3.68\times10^{-4}$ & 1.39 &    2.941 &  2.416 \\
    10 &   765 & $4.45\times10^{-3}$ & $6.01\times10^{-4}$ & 7.40 &   47.266 &  8.503 \\
    13 &  6744 & $6.80\times10^{-2}$ & $8.47\times10^{-4}$ & 80.29 &  946.296 & 20.799 \\
    15 & 28785 & $3.72\times10^{-1}$ & $1.15\times10^{-3}$ & 322.87 & 5164.777 & 34.223 \\
    \bottomrule
  \end{tabular}
\end{table}
The number of parameters grows linearly in $p$, while the number of partitions almost doubles with every additional variable. For the full likelihood, the cost of an evaluation becomes prohibitive already for moderate $p$. At $p=15$ a single evaluation of the composite likelihood is over $300$ times faster than the full one, and the ratio increases with $p$.

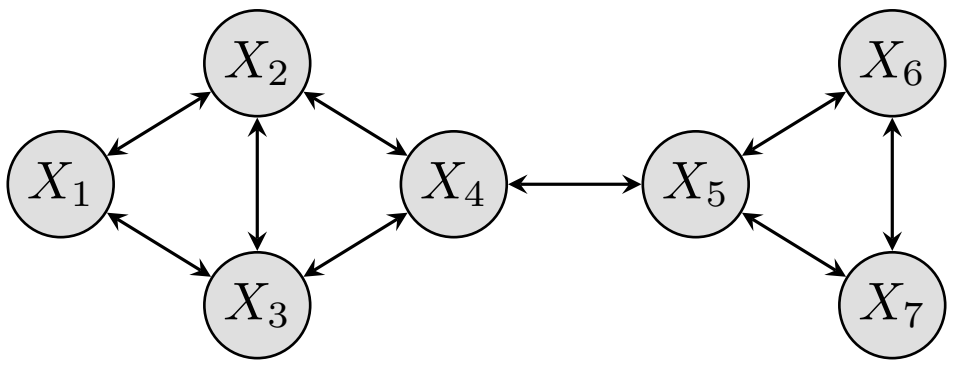
\begin{figure}
    \centering
    \begin{tikzpicture}[
        obs/.style={
            circle,
            draw=black,
            fill=gray!25,
            line width=0.5pt,
            minimum size=7mm,
            inner sep=0pt,
            font=\small
        },
        edge/.style={
            <->,
            draw=black,
            line width=0.6pt,
            >=stealth
        }
    ]
        \node[obs] (X1) at (0,0) {$X_1$};
        \node[obs] (X2) at (1.3,0.8) {$X_2$};
        \node[obs] (X3) at (1.3,-0.8) {$X_3$};
        \node[obs] (X4) at (2.6,0) {$X_4$};
        \node[obs] (X5) at (4.2,0) {$X_5$};
        \node[obs] (X6) at (5.5,0.8) {$X_6$};
        \node[obs] (X7) at (5.5,-0.8) {$X_7$};

        \draw[edge] (X1) -- (X2);
        \draw[edge] (X1) -- (X3);
        \draw[edge] (X2) -- (X3);
        \draw[edge] (X2) -- (X4);
        \draw[edge] (X3) -- (X4);
        \draw[edge] (X4) -- (X5);
        \draw[edge] (X5) -- (X6);
        \draw[edge] (X5) -- (X7);
        \draw[edge] (X6) -- (X7);
    \end{tikzpicture}
    \caption{Example of a bi-directed graph $\mathcal{G}=(V,E)$, where
    $V=\{1,2,3,4,5,6,7\}$ and
    $E=\{\{1,2\},\allowbreak\{1,3\},\allowbreak\{2,3\},\allowbreak\{2,4\},\allowbreak\{3,4\},\allowbreak
    \{4,5\},\allowbreak\{5,6\},\allowbreak\{5,7\},\allowbreak\{6,7\}\}$.}
    \label{fig:grase}
\end{figure}

\begin{figure}
    \centering
    \includegraphics[width=\linewidth]{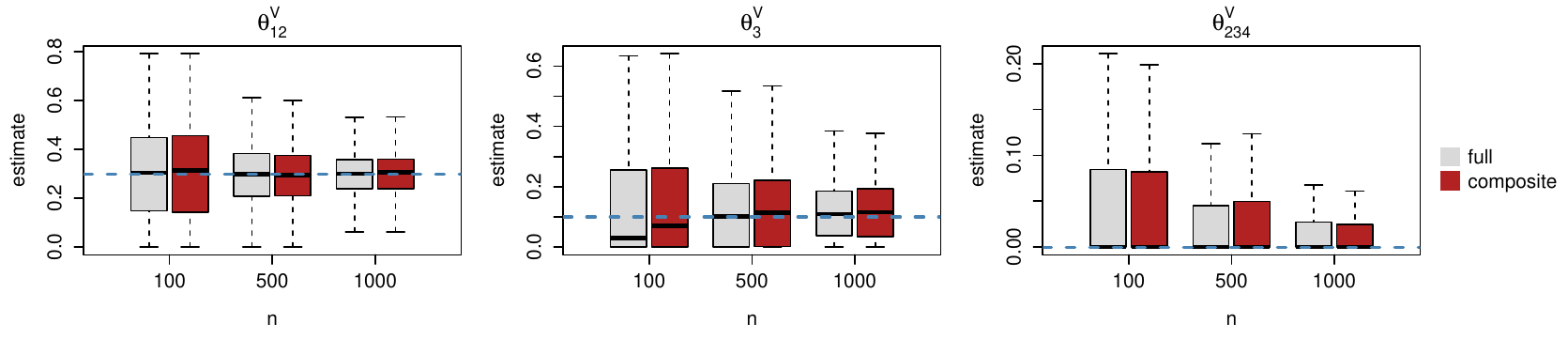}
    \caption{Boxplots of the estimates over $500$ replicates for $\theta_{12}^V$, $\theta_3^V$ and $\theta_{234}^V$, under the full and the composite likelihood, by sample size. The blue dashed lines indicate the true values; the true value of $\theta_{234}^V$ is zero.}
    \label{fig:add}
\end{figure}

Then, we have to check the reliability of the estimates of the composite likelihood and we focus on a single graph shown in Figure~\ref{fig:grase}, where $p=7$ and the cliques are $C_1=\{1,2,3\}$, $C_2=\{2,3,4\}$, $C_3=\{4,5\}$ and $C_4=\{5,6,7\}$.
We assign $\theta_1=0.35, \theta_2=0.4, \theta_3=0.1,\theta_4=0.4, \theta_5=0.4,\theta_6=0.6$ and $\theta_7=0.6$ to singleton effects, $\theta_{12}=0.3,\theta_{13}=0.2, \theta_{23}=0.15,\theta_{34}=0.4,\theta_{45}=0.2,\theta_{56}=0.1,\theta_{57}=0.1$ and $\theta_{67}=0.1$ to pairwise interactions, and $\theta_{123}=0.15$ and $\theta_{567}=0.2$ to only two third-order effects, while the remaining parameters are set to zero. Hence, each $X_j$ is distributed as a $\mathrm{GP}(1,1)$ and $X_2 \indep X_4$. We simulate observations from this distribution for sample sizes $n=100,500,1000$ and then fit for each $n$ the model setting random initial values between $0.2$ and $0.4$, both considering the full likelihood and the composite one. We repeat the simulation for $500$ different datasets in each case, in order to evaluate metrics on the distribution of the estimates, which are reported in Table~\ref{tab:first2}.
\begin{table}[b!]
  \centering
  \footnotesize
  \setlength{\tabcolsep}{3pt}
  \caption{Results over $500$ replicates for different sample sizes, reporting for each parameter the bias and root mean squared error (rmse) under the full and composite likelihood (c). The symbol $(*)$ indicates that the true parameter is zero.}
  \label{tab:first2}
  \begin{tabular}{lrrrrrrrrrrrr}
    \toprule
    & \multicolumn{4}{c}{$n=100$}
    & \multicolumn{4}{c}{$n=500$}
    & \multicolumn{4}{c}{$n=1000$} \\
    \cmidrule(lr){2-5}\cmidrule(lr){6-9}\cmidrule(lr){10-13}
    $\theta_A$
    & bias & bias(c) & rmse & rmse(c)
    & bias & bias(c) & rmse & rmse(c)
    & bias & bias(c) & rmse & rmse(c) \\
    \midrule
    $\theta_{1}$ &  0.012 &  0.012 &  0.232 &  0.228 &  0.011 &  0.013 &  0.127 &  0.127 &  0.009 &  0.010 &  0.102 &  0.104 \\
    $\theta_{12}$ & -0.003 &  0.001 &  0.199 &  0.199 & -0.005 & -0.006 &  0.116 &  0.117 & 0.000 & -0.001 &  0.090 &  0.091 \\
    $\theta_{13}$ & -0.001 & -0.002 &  0.169 &  0.166 & -0.008 & -0.011 &  0.107 &  0.107 & -0.006 & -0.008 &  0.079 &  0.080 \\
    $\theta_{123}$ &  0.005 &  0.001 &  0.148 &  0.145 &  0.003 &  0.006 &  0.099 &  0.100 & -0.001 &  0.001 &  0.078 &  0.079 \\
    $\theta_{2}$ & -0.069 & -0.062 &  0.255 &  0.256 & -0.032 & -0.026 &  0.143 &  0.140 & -0.022 & -0.019 &  0.107 &  0.109 \\
    $\theta_{23}$ & -0.031 & -0.035 &  0.136 &  0.136 & -0.022 & -0.030 &  0.096 &  0.100 & -0.010 & -0.016 &  0.079 &  0.080 \\
    $\theta_{24}(*)$ &  0.053 &  0.053 &  0.106 &  0.105 &  0.027 &  0.027 &  0.057 &  0.056 &  0.018 &  0.019 &  0.040 &  0.041 \\
    $\theta_{234}(*)$ &  0.058 &  0.056 &  0.112 &  0.108 &  0.029 &  0.031 &  0.057 &  0.060 &  0.018 &  0.018 &  0.036 &  0.037 \\
    $\theta_{3}$ &  0.046 &  0.055 &  0.206 &  0.208 &  0.025 &  0.032 &  0.124 &  0.128 &  0.020 &  0.026 &  0.101 &  0.104 \\
    $\theta_{34}$ & -0.065 & -0.065 &  0.192 &  0.189 & -0.023 & -0.024 &  0.097 &  0.097 & -0.020 & -0.020 &  0.064 &  0.065 \\
    $\theta_{4}$ & -0.036 & -0.036 &  0.257 &  0.259 & -0.027 & -0.026 &  0.145 &  0.148 & -0.015 & -0.018 &  0.099 &  0.103 \\
    $\theta_{45}$ & -0.010 & -0.009 &  0.168 &  0.168 & -0.004 & -0.004 &  0.095 &  0.097 & 0.000 &  0.001 &  0.067 &  0.068 \\
    $\theta_{5}$ & -0.069 & -0.072 &  0.270 &  0.275 & -0.036 & -0.036 &  0.168 &  0.170 & -0.022 & -0.023 &  0.121 &  0.123 \\
    $\theta_{56}$ &  0.070 &  0.072 &  0.185 &  0.185 &  0.036 &  0.036 &  0.118 &  0.118 &  0.023 &  0.024 &  0.086 &  0.087 \\
    $\theta_{57}$ &  0.073 &  0.073 &  0.184 &  0.183 &  0.031 &  0.031 &  0.109 &  0.109 &  0.017 &  0.017 &  0.087 &  0.088 \\
    $\theta_{567}$ & -0.055 & -0.056 &  0.146 &  0.147 & -0.027 & -0.028 &  0.098 &  0.099 & -0.021 & -0.021 &  0.077 &  0.078 \\
    $\theta_{6}$ & -0.078 & -0.080 &  0.257 &  0.257 & -0.041 & -0.042 &  0.141 &  0.142 & -0.022 & -0.022 &  0.103 &  0.104 \\
    $\theta_{67}$ &  0.080 &  0.081 &  0.193 &  0.193 &  0.035 &  0.035 &  0.114 &  0.114 &  0.023 &  0.023 &  0.087 &  0.088 \\
    $\theta_{7}$ & -0.086 & -0.086 &  0.254 &  0.253 & -0.039 & -0.039 &  0.136 &  0.136 & -0.017 & -0.018 &  0.106 &  0.106 \\
    \bottomrule
  \end{tabular}
\end{table}
For every $n$ and for each likelihood, the table reports the bias, that is the mean difference between the estimates and the true value across the replicates, and the root mean squared error, that is the square root of the mean of the squares of these differences. We show in Figure~\ref{fig:add} the boxplots of the estimates of $\theta_{12}^V$, $\theta_3^V$ and $\theta_{234}^V$ over the replicates, for the different sample sizes, where in the last case the true value is zero.
The parameters are well recovered under both the likelihoods, for every parameter and each sample size, and the model performs well also for $n=100$. The main difference between the sample sizes is given by the variability of the estimates, which decreases when $n$ grows. We have repeated this procedure for other graphs with different dimensions, obtaining similar results. We are also interested in testing the presence of some parameters, through the parametric bootstrap described in Section~\ref{sec:inf}. For results in Table~\ref{tab:first2}, we test the presence of $\theta_{24}$ and $\theta_{234}$, obtaining that often the procedure does not reject the null hypothesis even when the corresponding parameter estimate is not exactly on the boundary.

\subsection{Application: Flight delays in the US}
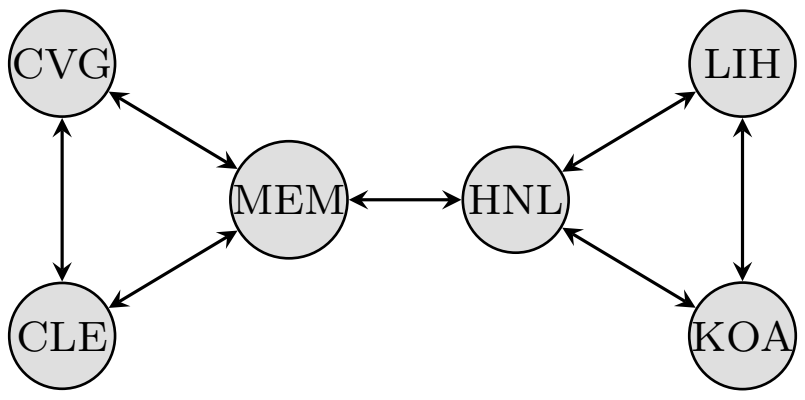
\begin{figure}[b!]
    \centering
    \begin{tikzpicture}[
        obs/.style={
            circle,
            draw=black,
            fill=gray!25,
            line width=0.5pt,
            minimum size=7mm,
            inner sep=0pt,
            font=\scriptsize
        },
        edge/.style={
            <->,
            draw=black,
            line width=0.6pt,
            >=stealth
        }
    ]
        \node[obs] (X1) at (0,-0.9) {$\mathrm{CLE}$};
        \node[obs] (X2) at (0,0.9) {$\mathrm{CVG}$};
        \node[obs] (X3) at (1.5,0) {$\mathrm{MEM}$};
        \node[obs] (X4) at (3,0) {$\mathrm{HNL}$};
        \node[obs] (X5) at (4.5,-0.9) {$\mathrm{KOA}$};
        \node[obs] (X6) at (4.5,0.9) {$\mathrm{LIH}$};

        \draw[edge] (X1) -- (X2);
        \draw[edge] (X1) -- (X3);
        \draw[edge] (X2) -- (X3);
        \draw[edge] (X4) -- (X6);
        \draw[edge] (X3) -- (X4);
        \draw[edge] (X4) -- (X5);
        \draw[edge] (X5) -- (X6);
    \end{tikzpicture}
    \caption{Bi-directed graph considered in the application about flight delays in the US.}
    \label{fig:usgra}
\end{figure}

We consider the dataset explained in \citet{hentschel2022}, available in the GitHub version of the R package \texttt{graphicalExtremes} \citep{engelke2026package}. It contains daily positive flight delays in the US, and we consider the total delays of arrivals and departures between $2005$ and $2019$, excluding $2020$ because of the pandemic. We restrict to a subsample of six airports to facilitate the proposal of a coherent graph on which to estimate the parameters. Specifically, we consider CLE (\textit{Cleveland Hopkins International Airport}), CVG (\textit{Cincinnati/Northern Kentucky International Airport}), MEM (\textit{Memphis International Airport}), HNL (\textit{Daniel K. Inouye International Airport}), KOA (\textit{Ellison Onizuka Kona International Airport}) and LIH (\textit{Lihue Airport}). These airports belong to two different parts of the US, with $\mathrm{CLE}$, $\mathrm{CVG}$ and $\mathrm{MEM}$ in the Midwest and the Mid-South, and $\mathrm{HNL}$, $\mathrm{KOA}$ and $\mathrm{LIH}$ in Hawaii. After removing the $43$ days with missing values among the $5235$ available, we obtain $n=5192$ observations. We expect a strong association within the two groups, since the airports are close. Furthermore, $\mathrm{HNL}$ is the main airport of Hawaii and $\mathrm{MEM}$ is the closest one of the first group, so that they may show some residual dependence. For this reason, we consider the cliques $(\mathrm{CLE}, \mathrm{CVG}, \mathrm{MEM})$, $(\mathrm{HNL}, \mathrm{KOA}, \mathrm{LIH})$ and $(\mathrm{MEM}, \mathrm{HNL})$. We show the related graphical structure in Figure~\ref{fig:usgra}.

\begin{figure}
\centering
\includegraphics[width=\linewidth]{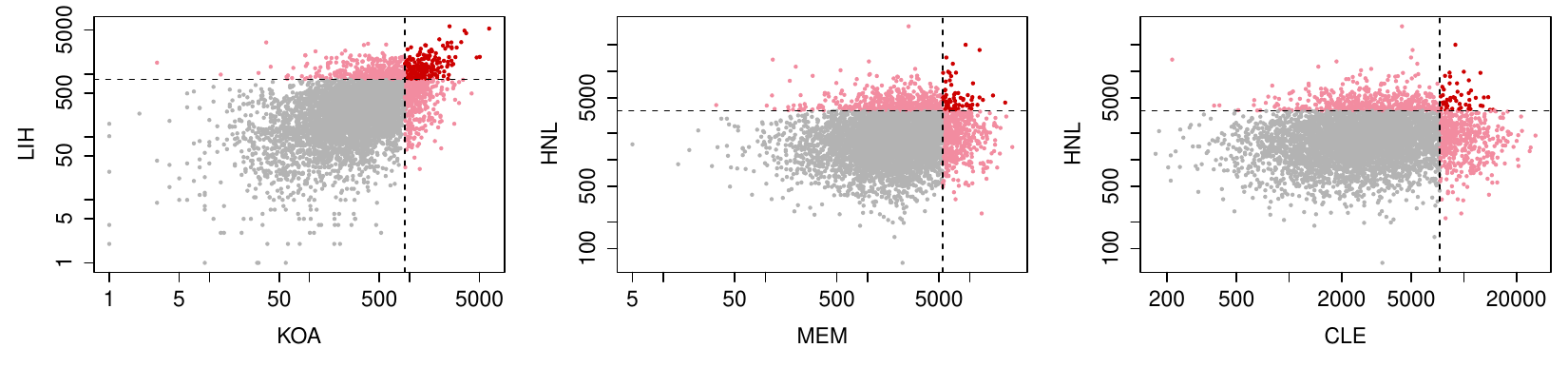}
\caption{Bivariate scatterplots on the logarithmic scale for three pairs of airports, with the thresholds at the marginal $0.90$ quantiles (dashed lines). Joint exceedances are represented with red points, while pink points indicate exceedances of a single variable.}
\label{fig:regions}
\end{figure}

As described in Section~\ref{sec:ext}, in multivariate extremes we model the observations above high thresholds, where the GP margins are justified. Thus, for each airport we fix a threshold $u_j$ at the marginal quantile level $q=0.90$, keeping all the $5192$ observations and censoring the values below the thresholds. We show in Figure~\ref{fig:regions} the bivariate scatterplots for three pairs, highlighting the regions defined by the censored components.
Moreover, in the Supplementary material we report the number of joint exceedances for each pair of airports. Then, we fit a GP distribution to the exceedances of each airport, and the QQ-plots in the Supplementary material support this assumption. We evaluate the absent edges of the proposed graph through the distance correlation permutation tests \citep{szekely2007} on the rank-transformed censored observations, with a Bonferroni correction at the overall level $0.05$, and they are not significant.

Then, to also allow AD pairs, as discussed in Section~\ref{sec:ext}, we consider standardized margins, following \citet{bortot2016latent}. Thus, we apply to the values above the thresholds the transformation $(1-q)^{-1}\big(1+\hat\xi_j(X_j-u_j)/\hat\sigma_j\big)^{1/\hat\xi_j}-1$, where $\hat\xi_j$ and $\hat\sigma_j$ are the GP estimates discussed previously. Since for each variable $\hat\xi_j>0$, this transformation is componentwise and strictly increasing, and the independence structure is preserved. Hence, we first estimate the margins and then the interaction parameters, with a two-stage approach.

The transformed marginal survival function is approximately $(1+y_j)^{-1}$ for $y_j\geq v$, where $v=(1-q)^{-1}-1=9$. We censor transformed observations at $v$ and fit the MP model without imposing $\theta^j=1$, to assess whether the fitted marginal sums recover this value. In particular, the conditional excess $Y_j-v\mid Y_j>v$ has the target distribution $\mathrm{GP}(1,1+v)$, rather than $\mathrm{GP}(1,1)$. Starting from random initial values, we estimate the parameters by maximizing both the censored full likelihood and the censored composite likelihood on the cliques. We show the results in Table~\ref{tab:flights}.
\begin{table}
  \centering
  \small
  \caption{Estimated parameters for the flight delay data under the censored full and composite likelihoods, with the $0.10$ and $0.90$ quantiles of $100$ parametric bootstrap estimates in parentheses.}
  \label{tab:flights}
  \begin{tabular}{lcccc}
    \toprule
    & \multicolumn{2}{c}{Full} & \multicolumn{2}{c}{Composite} \\
    \cmidrule(lr){2-3} \cmidrule(lr){4-5}
    $\theta_D$ & Estimate & $(q_{0.10},q_{0.90})$ & Estimate & $(q_{0.10},q_{0.90})$ \\
    \midrule
    $\theta_{\mathrm{CLE}}$ & 0.000 & (0.000, 0.030) & 0.000 & (0.000, 0.023) \\
    $\theta_{\mathrm{CLE,CVG}}$ & 0.226 & (0.197, 0.246) & 0.226 & (0.187, 0.250) \\
    $\theta_{\mathrm{CLE,MEM}}$ & 0.031 & (0.004, 0.047) & 0.031 & (0.005, 0.046) \\
    $\theta_{\mathrm{CLE,CVG,MEM}}$ & 0.758 & (0.730, 0.792) & 0.757 & (0.731, 0.799) \\
    $\theta_{\mathrm{CVG}}$ & 0.000 & (0.000, 0.027) & 0.000 & (0.000, 0.023) \\
    $\theta_{\mathrm{CVG,MEM}}$ & 0.030 & (0.006, 0.043) & 0.030 & (0.000, 0.048) \\
    $\theta_{\mathrm{MEM}}$ & 0.184 & (0.153, 0.213) & 0.183 & (0.145, 0.218) \\
    $\theta_{\mathrm{MEM,HNL}}$ & 0.000 & (0.000, 0.020) & 0.000 & (0.000, 0.014) \\
    $\theta_{\mathrm{HNL}}$ & 0.000 & (0.000, 0.023) & 0.000 & (0.000, 0.021) \\
    $\theta_{\mathrm{HNL,KOA}}$ & 0.176 & (0.139, 0.200) & 0.172 & (0.145, 0.198) \\
    $\theta_{\mathrm{HNL,LIH}}$ & 0.134 & (0.100, 0.152) & 0.131 & (0.100, 0.155) \\
    $\theta_{\mathrm{HNL,KOA,LIH}}$ & 0.706 & (0.674, 0.746) & 0.705 & (0.668, 0.733) \\
    $\theta_{\mathrm{KOA}}$ & 0.010 & (0.000, 0.045) & 0.011 & (0.000, 0.041) \\
    $\theta_{\mathrm{KOA,LIH}}$ & 0.104 & (0.075, 0.122) & 0.104 & (0.078, 0.130) \\
    $\theta_{\mathrm{LIH}}$ & 0.052 & (0.030, 0.088) & 0.054 & (0.031, 0.088) \\
    \bottomrule
  \end{tabular}
\end{table}
The results are very coherent in the two cases, with marginal sums close to one, and several singleton parameters are estimated as null with both estimation procedures. We have obtained similar results also with different initial values or richer choices of the cliques. We report in Table~\ref{tab:flights} the $0.10$ and $0.90$ quantiles of the bootstrap estimates, where each simulated sample is censored as the data, so that they are conditional on the estimated marginal transformation. The interaction parameter of $\mathrm{MEM}$ and $\mathrm{HNL}$ is estimated as zero under both likelihoods, and the estimates support the presence of two separate cliques. In both cliques the triplet effects are strong, but there are also some relevant pairwise parameters. More specifically, the pair $(\mathrm{CLE},\mathrm{CVG})$ shows the strongest pairwise parameter, which, added to the triplet effect, accounts for nearly all of both marginal shape sums. This pair is close to the AD boundary, but the fitted model classifies it as AI because its shared parameter is smaller than both marginal sums. We estimate the parameters also considering a pairwise composite likelihood, which gives similar shared masses for the pairs. Nevertheless, since the pairwise likelihood does not identify the triplet effects, the maximizer we obtain assigns more mass to triplet effects and estimates some pairwise parameters as zero. For example, the effect of the Hawaiian triplet is $0.807$ instead of $0.705$.

\begin{figure}[b!]
    \centering
    \includegraphics[width=\linewidth]{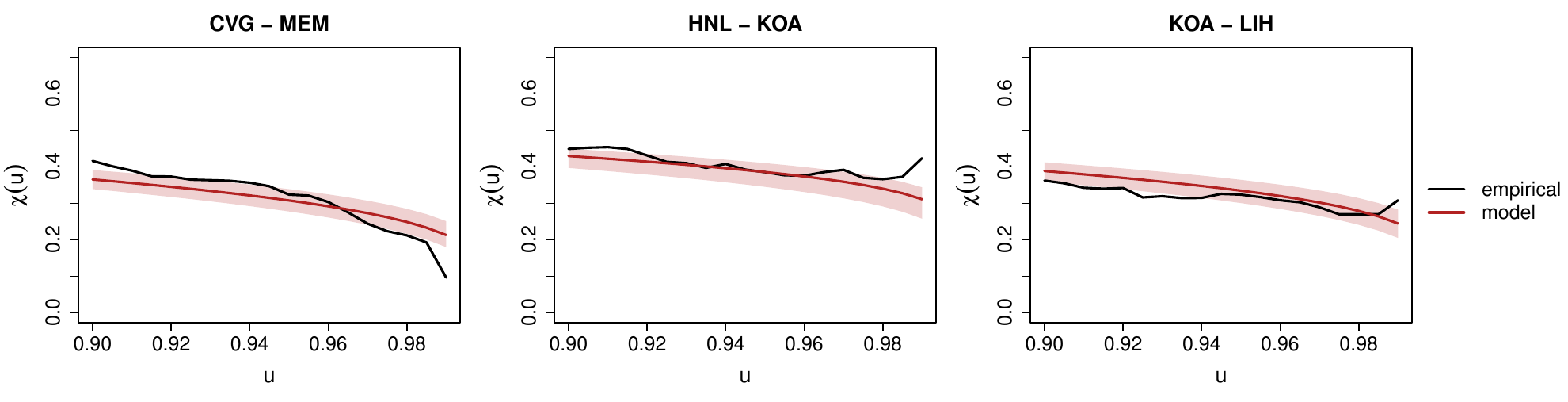}
    \caption{Empirical (black) and model-based (red) $\chi_{ij}(u)$ curves for four pairs of airports, with $95\%$ parametric bootstrap bands for the model-based curves. The model-based trajectory is obtained by the estimates of the clique-based composite likelihood.}
    \label{fig:band}
\end{figure}

We compare the residual tail coefficients obtained from the estimates through \eqref{eq:eta} with the empirical ones, computed with the Hill estimator \citep{hill1975simple} after transforming the margins to standard Pareto. The model coefficients are similar under the two likelihoods and agree with the empirical ones, even if some differences exist, capturing for example the large coefficient of the pair $(\mathrm{HNL},\mathrm{KOA})$. Nevertheless, the coefficients of the pairs in the first clique tend to be overestimated by the model. To evaluate the asymptotic behavior and the goodness of fit, we compare in Figure~\ref{fig:band} some empirical $\chi_{ij}(u)$ with those given in closed form by \eqref{eq:chiu}, obtaining a good agreement.
This reconstruction appears slightly worse for pairs where the tail dependence is overestimated by the model.

\begin{figure}
    \centering
    \includegraphics[width=\linewidth]{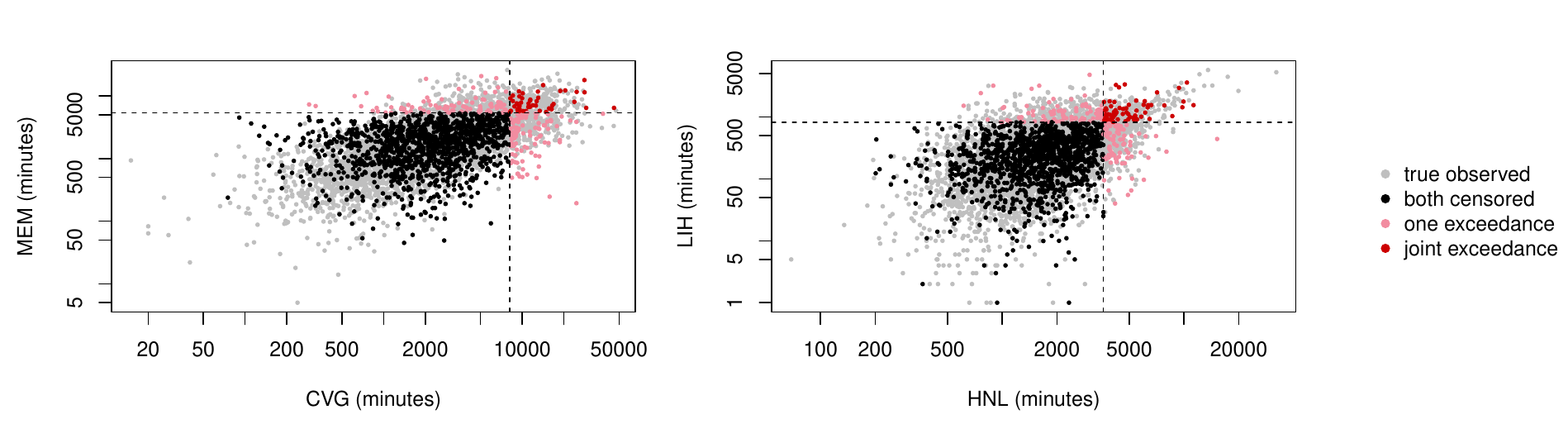}
    \caption{Observed data (grey) and simulations from the fitted $\mathrm{MP}$ distribution for two pairs, on the logarithmic scale. Marginal thresholds are indicated by dashed lines, while generated observations are colored by region.}
    \label{fig:generat}
\end{figure}

Furthermore, the stochastic construction in Algorithm~\ref{alg:gener} allows us to easily simulate from the fitted model. We generate observations from the whole distribution, also considering values below the thresholds. Above the thresholds we transform the new observations back to the original scale through the GP estimates. For the values below the thresholds, we use the empirical quantiles, as in the semi-parametric marginal model of \citet{coles1991}. Hence, the values below the thresholds are only illustrative. In Figure~\ref{fig:generat} we compare, on the logarithmic scale, the observed and simulated data for the pairs $(\mathrm{CVG}, \mathrm{MEM})$ and $(\mathrm{HNL}, \mathrm{LIH})$, coloring the simulated points according to the region.
In the regions with at least one exceedance, the simulated data agree with the observed ones. Moreover, as suggested by the estimates, the dependence persists further in the tail for the second pair, although both displayed pairs remain AI under the fitted parameters.

As mentioned in Section~\ref{sec:graf}, another advantage is the local computation of quantities such as conditional probabilities, which have closed-form expressions. When reporting such quantities on the original scale, the marginal transformation has to be inverted, and full uncertainty assessment should propagate uncertainty in the marginal parameters together with that in $\theta^V$. The bootstrap summaries reported here condition on the fitted marginal transformation. In Table~\ref{tab:condprob} we show, for two pairs of cliques with a shared vertex, the probability that all the airports in their union exceed their respective marginal quantiles of level $0.92$ of the margins fitted with the composite likelihood, given that the shared airport exceeds its own quantile. Exploiting \eqref{eq:prob}, this probability can be written through lower-dimensional survival functions.
\begin{table}[b!]
  \centering
  \small
    \caption{Probabilities that all the airports in two cliques exceed their fitted $0.92$ quantiles, given that the shared airport does, with the number of joint exceedances and the $0.10$ and $0.90$ quantiles of $100$ parametric bootstrap estimates of the probabilities.} 
  \label{tab:condprob}
  \begin{tabular}{lllrrc}
    \toprule
    $C_1$ & $C_2$ & Separator & Joint days & Probability & $(q_{0.10},q_{0.90})$ \\
    \midrule
    $\{\mathrm{HNL,KOA,LIH}\}$ & $\{\mathrm{MEM,HNL}\}$ & $\mathrm{HNL}$ & 11 & 0.019 & (0.017, 0.020) \\
    $\{\mathrm{CLE,CVG,MEM}\}$ & $\{\mathrm{MEM,HNL}\}$ & $\mathrm{MEM}$ & 12 & 0.017 & (0.016, 0.019) \\
    \bottomrule
  \end{tabular}
\end{table}
These quantiles of level $0.92$ correspond to daily delays, in minutes, of $7798$ for $\mathrm{CLE}$, $8834$ for $\mathrm{CVG}$, $5937$ for $\mathrm{MEM}$, $3788$ for $\mathrm{HNL}$, $1005$ for $\mathrm{KOA}$ and $920$ for $\mathrm{LIH}$.

As a benchmark, we consider the product of the univariate conditional probabilities given the event of exceedance of the separator, which corresponds to conditional independence of the other airports. This product is equal to $0.0127$ in the first case and $0.0095$ in the second, which are smaller than the values in Table~\ref{tab:condprob}. This shows that the dependence among the airports of each clique strongly increases the probability of the joint event. Computing these probabilities in this way is particularly useful, since the joint event is rare in practice. Only a few days exceed this level simultaneously, so the empirical estimate is very sensitive to single observations.

\section{Discussion and further directions}
\label{sec:concl}
In this paper, we have discussed a specification of a multivariate distribution with Pareto margins that appears particularly suitable for handling hybrid dependence structures at both the marginal and asymptotic levels by exploiting a representation with a bi-directed graph. The graph also indicates which pairs can be AD, since they must be adjacent with the same neighbors. Moreover, this graphical distribution allows us to estimate the parameters through a composite likelihood based on the cliques of the graph. Simulation studies showed that this procedure provides estimates close to the true parameters and that this likelihood approach reduces the computational costs, while still providing reliable estimates. The real data application about daily flight delays for six airports in the US also confirms the advantages of the proposed model.

The graphical structure also suggests that the estimates can be obtained locally by exploiting the different cliques, but we still need a procedure that makes them coherent, for instance by projecting them onto the global parameters. Moreover, the sum-product algorithm of \citet{JMLR:v12:huang11a} can be exploited to compute the full likelihood efficiently when the graph is a block graph. Furthermore, the clique-based likelihood approach requires a candidate graph, but the distance-based correlation proposal can be limiting, particularly for large $p$. For this reason, we aim to develop a method for selecting the graphical structure jointly with the parameter estimation, starting from specific structures such as trees or block graphs.

Moreover, applications to extreme values can be limiting, both because of the two phases in which we estimate the marginal and dependence parameters, and because of the issues that arise when $p$ grows. Although the censored likelihood uses all the observations, the information on the interactions of high order still comes from the observations in which many variables exceed the threshold, which become rare, and the computational cost grows with the size of the cliques. To handle more complex forms of asymptotic dependence, we could introduce small changes to the specification of the model, exploiting that in the Gamma-Mixture Generalized Pareto distribution, the joint survival function is equivalent to the Laplace transform of the Gamma distributed variables, or considering other proposals in the literature \citep{lescart2026}.

\section*{Acknowledgments}
The authors thank Sebastian Engelke for his comments and suggestions during the development of this work.

\appendix
\renewcommand{\theequation}{A.\arabic{equation}}
\setcounter{equation}{0}

\section{Proofs}

\subsection{Supporting lemma}
\label{app:lemma}
For some of the proofs in this section it is useful to introduce the following result. 
\begin{lemma}
\label{lem:two}
    Consider a vector $\theta^V = (\theta^V_D \mid \emptyset \neq D \subseteq V)$ and, for a pair of non-empty subsets $A,B \subset V$ with $A \cup B = V$, let $\theta^A$ and $\theta^B$ be the vectors computed from \eqref{eq:part}. If $\theta_D^V=0$ for every $D$ such that both $D \cap (A \setminus B) \neq \emptyset$ and $D \cap (B \setminus A) \neq \emptyset$, then a necessary condition for $\theta_D^V$, with $\emptyset \neq D \subseteq V$, to be non-zero is that either $D \subseteq A$ or $D \subseteq B$ and, furthermore, the following conditions hold. If $D \subseteq A$ with $D \not\subseteq A \cap  B$ then $\theta_D^{V} = \theta_D^A$. If $D \subseteq B$ with $D \not\subseteq A \cap  B$ then $\theta_D^{V} = \theta_D^B$. If $A \cap B \neq \emptyset$ and $D \subseteq A \cap B$ then $\theta_D^{V}=\theta_D^A + \theta_D^B-\theta_D^{A \cap B}$ where $\theta^{A \cap B}$ is computed from \eqref{eq:part}.
\end{lemma}
\begin{proof}
    A set meeting both $A\setminus B$ and $B\setminus A$ has zero parameter by assumption, so every non-zero parameter is indexed by a subset of $A$ or of $B$. We now prove the first identity. From \eqref{eq:part}, for $\emptyset\neq D\subseteq A$ with $D\not\subseteq A\cap B$, we have
    \begin{equation*}
        \theta_D^A=\sum_{D' \subseteq V \setminus A} \theta_{D \cup D'}^{V} = \sum_{D' \subseteq B \setminus A} \theta_{D \cup D'}^{V} = \theta_D^{V}
    \end{equation*}
    where the last equality holds since $D \cap (A \setminus B) \neq \emptyset$ and so the only term in the sum that can be positive is $\theta_D^{V}$. The same argument can be used to prove the second condition. Finally, we show that the third condition holds true. From \eqref{eq:part} we have
    \begin{align}
    \nonumber
        \theta_D^{A \cap B} &= \sum_{D' \subseteq V \setminus (A \cap B)} \theta_{D \cup D'}^{V} = \sum_{D' \subseteq (A \setminus B) \cup (B \setminus A)} \theta_{D \cup D'}^{V}\\
        \label{eq:ali}
        &= \sum_{\emptyset \neq D' \subseteq A \setminus B} \theta_{D \cup D'}^{V} + \sum_{\emptyset \neq D' \subseteq B \setminus A} \theta_{D \cup D'}^{V}+ \theta_D^{V}\\
        \nonumber
        &= \sum_{D' \subseteq A \setminus B} \theta_{D \cup D'}^{V} + \sum_{D' \subseteq B \setminus A} \theta_{D \cup D'}^{V} - \theta_D^{V}\\
        \nonumber
        &= \theta_D^B + \theta_D^A - \theta_D^{V}
    \end{align}
    where \eqref{eq:ali} follows because $\theta_D^{V}\neq 0$ only if either $D \subseteq A$ or $D \subseteq B$. Hence, $\theta_D^{A \cap B} = \theta_D^B + \theta_D^A - \theta_D^{V}$ and, therefore, we obtain the required result $\theta_D^{V} = \theta_D^B + \theta_D^A - \theta_D^{A \cap B}$.
    
\end{proof}

\subsection{Proof of Proposition~\ref{prop:closure}}
\label{app:marg}
If $A=V$ then the result is trivially true. We consider therefore the case where $A \subset V$, so that we can write the survival function of $X_V$ as
\begin{equation*}
    \begin{split}
    \bar F (x_V) &=\mathrm{Pr}(X_A > x_A, X_{V \setminus A} > x_{V \setminus A}) \\
    &=  \prod_{D' \subseteq A} \:\: \prod_{D'' \subseteq V \setminus A: \:D'\cup D'' \neq \emptyset} \left(1+ \sum_{j \in D' \cup D''} \frac{x_j}{\lambda_j} \right)^{-\theta_{D' \cup D''}}.
    \end{split}
\end{equation*}
The survival function of $X_A$ is obtained by setting $x_{V \setminus A} = 0$, so that
\begin{align*}
        \bar F (x_A) &=\mathrm{Pr}(X_A > x_A, X_{V \setminus A} > 0)\\
        &= 
        \prod_{D' \subseteq A} \:\: \prod_{D'' \subseteq V \setminus A: \:D'\cup D'' \neq \emptyset}
        \left(1+ \sum_{j \in D' } \frac{x_j}{\lambda_j} \right)^{-\theta_{D' \cup D''}}\\
        &= 
        \prod_{\emptyset\neq D' \subseteq A, D'' \subseteq V \setminus A}
        \left(1+ \sum_{j \in D' } \frac{x_j}{\lambda_j} \right)^{-\theta_{D' \cup D''}}\\
        &= \prod_{\emptyset \neq D' \subseteq A} \left( 1+ \sum_{j \in D'} \frac{x_j}{\lambda_j} \right)^{-\sum_{D''\subseteq {V \setminus A}} \theta_{D' \cup D''}} \\
        &= \prod_{\emptyset \neq D \subseteq A} \left( 1+ \sum_{j \in D} \frac{x_j}{\lambda_j} \right)^{-\theta_D^{A}}.
\end{align*}
Thus, $X_A \sim \text{MP}(\theta^{A},\lambda_A)$.

\subsection{Proof of Proposition~\ref{prop:ind}}
\label{app:dep}
To prove this proposition, we use the fact that independence is equivalent to the factorization of the joint survival function into the product of the marginal survival functions \citep{durrett2019probability}. The equivalence of (ii) and (iii) follows immediately from the definition of $\theta_{ij}^{ij}$ in \eqref{eq:part}. We now show that (ii) $\Rightarrow$ (i). The joint survival function for $X_{A\cup B}$ is \eqref{eq:marg}, considering $A \cup B$ instead of $A$. By (ii) $\theta_D^{V}=0$ for each $D$ such that $D \cap A \neq \emptyset$ and $D \cap B \neq \emptyset$, then also $\theta_D^{A \cup B}$ is equal to zero, because $\theta_D^{A \cup B} = \sum_{D' \subseteq V\setminus (A \cup B)} \theta^V_{D \cup D'}$ and every term $\theta^V_{D \cup D'}$ in the sum is equal to zero. Therefore, we can write the joint survival of $X_{A \cup B}$ as
\begin{equation*}
    \bar F(x_{A \cup B}) = \Bigg\{ \prod_{\emptyset \neq D \subseteq A} (1 + \sum_{j \in D} x_j)^{-\theta_D^{A \cup B}} \Bigg\} \Bigg\{ \prod_{\emptyset \neq D \subseteq B} (1 + \sum_{j \in D} x_j)^{-\theta_D^{A \cup B}} \Bigg\}.
\end{equation*}
By Lemma~\ref{lem:two} we know that for $\emptyset \neq D \subseteq A$ it holds $\theta_D^{A \cup B} = \theta_D^A$ and analogously for $B$. Therefore, we can factorize the previous equation as
\begin{equation*}
    \bar F(x_{A \cup B}) = \Bigg\{ \prod_{\emptyset \neq D \subseteq A} (1 + \sum_{j \in D} x_j)^{-\theta_D^{A}} \Bigg\} \Bigg\{ \prod_{\emptyset \neq D \subseteq B} (1 + \sum_{j \in D} x_j)^{-\theta_D^{B}} \Bigg\} = \bar F(x_{A}) \bar F(x_{B}).
\end{equation*}
Thus, the joint survival function of $X_{A \cup B}$, distributed as $\mathrm{MP}(\theta^{A \cup B})$, factorizes into two independent components, with respective distributions $\mathrm{MP}(\theta^{A})$ and $\mathrm{MP}(\theta^{B})$. The proof that (i) $\Rightarrow$ (ii) is by contradiction. We assume that there exists a set $D$ such that $D \cap A \neq \emptyset$ and $D \cap B \neq \emptyset$, with $\theta_D \neq 0$ and we show that this does not preserve independence. Then there exist a pair $\{i,j\}\subseteq D$ such that $i \in A\cap D$ and $j \in B \cap D$. It follows from \eqref{eq:part} that $\theta_{D}^V >0$ implies $\theta_{ij}^{ij}>0$ and that the survival function of $X_{\{i,j\}}$ is
\begin{equation*}
    \bar F(x_i,x_j) = (1+x_i)^{-\theta_{i}^{ij}}(1+x_j)^{-\theta_{j}^{ij}}(1+x_i+x_j)^{-\theta_{ij}^{ij}}.
\end{equation*}
The presence of $(1+x_i+x_j)^{-\theta_{ij}^{ij}}$ prevents factorization of the survival function, thus violating the assumption of independence. Then $X_i$ and $X_j$ are not independent and consequently also $X_A$ and $X_B$ are not independent. 

\subsection{Proof of Proposition~\ref{prop:grap}}
\label{app:grap}
We first show that the pairwise dual Markov property holds. This follows from Proposition~\ref{prop:ind}, since $\theta_{ij}^{ij}=0$ if and only if $X_i \indep X_j$. We now prove that the pairwise property implies the connected set property, and hence the global one. Let $A$ be a disconnected subset of $V$, and write $A = A_1 \cup A_2 \cup \dots \cup A_r$, considering $A$ as the union of $r$ connected components. We denote $A'=A_2\cup \dots \cup A_r$. Since $A_1$ and $A'$ are disconnected, it follows that $\theta_{ij}^{ij}=0$ for all $i \in A_1, j \in A'$. Hence, by Proposition~\ref{prop:ind}, $X_{A_1} {\indep} X_{A'}$. The result then follows by iterating this argument over the connected components of $A$, which establishes the connected set Markov property and thus the global Markov property. The equivalence with $\theta_D^V=0$ for $D$ that is not complete is given by Proposition~\ref{prop:ind}.

\subsection{Proof of Proposition~\ref{prop:separator}}
\label{app:factor}
First, it holds that $\theta_D^{A \cup B}=0$ for every non-empty $D \subseteq A \cup B$ with both $D \not\subseteq A$ and $D \not\subseteq B$ because it involves at least one variable of $A \setminus B$ and one variable of $B \setminus A$ and it is zero by Proposition~\ref{prop:grap}. The three conditions on the parameters are given by Lemma~\ref{lem:two}. In fact the statements are equivalent considering $V=A \cup B$. Also the proof is equivalent, applying the same process to the vector of parameters $\theta^{A \cup B}$ obtained by \eqref{eq:part}. Now we prove the factorization of the joint survival function. To simplify, we define $S=A\cap B$ and we consider $A \cap B \neq \emptyset$. From the graphical assumption it follows that $X_{A \setminus B} \indep X_{B \setminus A}$. By Lemma~\ref{lem:two} we know that every subset $D \subseteq A \cup B$ with $\theta_D^{A\cup B}>0$ is therefore contained either in $A$ or in $B$ and those contained in both groups are exactly the subsets of $S$. In particular $\theta_D^{A}=\theta_D^{A \cup B}$ for $D \subseteq A$ not contained in $S$, $\theta_D^{B}=\theta_D^{A \cup B}$ for $D \subseteq B$ not contained in $S$, and $\theta_D^{A}+\theta_D^{B}-\theta_D^{S}=\theta_D^{A \cup B}$ for $D \subseteq S$. Thus, we can write%

{\scriptsize
\begin{align*}
    \bar F(x_{A \cup B}) &= \prod_{\emptyset \neq D \subseteq A \cup B} \big( 1 + \sum_{j \in D} x_j \big)^{-\theta_D^{A \cup B}}\\
    &= \prod_{\emptyset \neq D \subseteq A:D\cap(A \setminus S)\neq\emptyset} \big( 1 + \sum_{j \in D} x_j \big)^{-\theta_D^{A \cup B}} \prod_{\emptyset \neq D \subseteq B:D\cap(B \setminus S)\neq\emptyset} \big( 1 + \sum_{j \in D} x_j \big)^{-\theta_D^{A \cup B}} \prod_{\emptyset \neq D \subseteq S} \big( 1 + \sum_{j \in D} x_j \big)^{-\theta_D^{A \cup B}}\\
    &= \prod_{\emptyset \neq D \subseteq A:D\cap(A \setminus S)\neq\emptyset} \big( 1 + \sum_{j \in D} x_j \big)^{-\theta_D^{A}} \prod_{\emptyset \neq D \subseteq A :D\cap(A \setminus S)=\emptyset} \big( 1 + \sum_{j \in D} x_j \big)^{-\theta_D^{A}}\\
    &\quad \times \prod_{\emptyset \neq D \subseteq B:D\cap(B \setminus S)\neq\emptyset} \big( 1 + \sum_{j \in D} x_j \big)^{-\theta_D^{B}} \prod_{\emptyset \neq D \subseteq B :D\cap(B \setminus S)=\emptyset} \big( 1 + \sum_{j \in D} x_j \big)^{-\theta_D^{B}}  \prod_{\emptyset \neq D \subseteq S} \big( 1 + \sum_{j \in D} x_j \big)^{\theta_D^{S}}\\
    &= \frac{\prod_{\emptyset \neq D \subseteq A} \big( 1 + \sum_{j \in D} x_j \big)^{-\theta_D^{A}} 
    \times
    \prod_{\emptyset \neq D \subseteq B} \big( 1 + \sum_{j \in D} x_j \big)^{-\theta_D^{B}}}{\prod_{\emptyset \neq D \subseteq S} \big( 1 + \sum_{j \in D} x_j \big)^{-\theta_D^{S}}} = \frac{\bar F(x_{A}) \bar F(x_{B})}{\bar F(x_{S})} 
\end{align*}}%
where $\bar F(x_{A \cup B})$ is equal to the three factors since their index sets are disjoint and their union includes each $D \subseteq A \cup B$ with $\theta_D^{A\cup B}>0$.

Clearly if $A \cap B = \emptyset$ we have imposed $\bar F(x_{A \cap B})=1$ and the equality is trivial by Proposition~\ref{prop:ind}.

\subsection{Proof of Corollary~\ref{cor:sconn}}
\label{app:corscon}
First, $A'$ and $B'$ are not connected in $\mathcal{G}$, so $X_{A'} \indep X_{B'}$. Then, $A$ and $B$ satisfy the condition of Proposition~\ref{prop:separator} since $A \setminus B = A'$ and $B \setminus A = B'$ and so we obtain
\begin{equation*}
    \bar F(x_{A \cup B}) = \frac{ \bar F (x_A) \bar F (x_B)}{ \bar F (x_{Q})}.
\end{equation*}

\subsection{Proof of Proposition~\ref{prop:rel}}
\label{app:rel}
To prove \eqref{eq:prob} we first divide both sides of \eqref{eq:factors} by $\mathrm{Pr}(X_{A\cap B}>x_{A\cap B})$ and we get
\begin{equation*}
    \bar F(x_{A\cup B} \mid X_{A \cap B}>x_{A \cap B})
     = \frac{\bar F(x_{A})}{\bar F(x_{A\cap B})} \cdot \frac{\bar F(x_{B})}{\bar F(x_{A\cap B})}.
\end{equation*}
By definition of conditional probability and since $A=(A\setminus B)\cup(A\cap B)$,
\begin{equation*}
    \frac{\bar F(x_{A})}{\bar F(x_{A\cap B})} = \frac{\mbox{Pr}(X_{A\setminus B}>x_{A\setminus B},\, X_{A\cap B}>x_{A\cap B})}{\mbox{Pr}(X_{A\cap B}>x_{A\cap B})} = \bar F(x_{A\setminus B} \mid X_{A\cap B}>x_{A\cap B}),
\end{equation*}
and analogously for the set $B$. Since the quantity $\bar F(x_{A\cup B} \mid X_{A \cap B}>x_{A \cap B})$ is equivalent to $\bar F(x_{(A\setminus B)\cup (B\setminus A)} \mid X_{A\cap B}>x_{A \cap B})$, we obtain \eqref{eq:prob}.

Since, for a certain $x_{A \cap B}$, $\bar F(x_{A\setminus B} \mid X_{A \cap B}>x_{A \cap B})$ depends only on $x_{A\setminus B}$ and $\bar F(x_{B\setminus A} \mid X_{A \cap B}>x_{A \cap B})$ depends only on $x_{B\setminus A}$, we conclude that $X_{A\setminus B} \indep X_{B\setminus A} \mid \{X_{A\cap B} > x_{A\cap B}\}$.

\subsection{Proof of Corollary~\ref{theo:indep}}
\label{app:theorem}
We consider Proposition~\ref{prop:rel} with $A=A'\cup Q$ and $B=B'\cup Q$. Then, $A\cap B=Q$, $A\setminus B=A'$ and $B\setminus A=B'$ that are not connected in $\mathcal{G}$. Thus, applying \eqref{eq:mid} we get exactly \eqref{eq:eqq}.

\subsection{Proof of Corollary~\ref{cor:undir}}
\label{app:undir}
Since $S$ separates $A$ and $B$, no edge joins $A$ to $B$. Apply Corollary~\ref{theo:indep} with $A'=A$, $B'=B$ and $Q=S$ to obtain \eqref{eq:sepmid}.

\subsection{Proof of Theorem~\ref{prop:marcomp}}
\label{app:marcomp}
By \eqref{eq:part}, for every $\emptyset \neq D \subseteq V$ we know that $\theta_D^D=\sum_{D'\subseteq V\setminus D}\theta_{D\cup D'}^V$, which is a sum over all the subsets of $V$ containing $D$. Since this holds for every subset, we apply the M\"obius inversion obtaining
\begin{equation*}
    \theta_D^V = \sum_{D'\subseteq V\setminus D} (-1)^{|D'|}\, \theta_{D\cup D'}^{D\cup D'}.
\end{equation*}
Now we show that $\theta_{D\cup D'}^{D\cup D'}=\psi_{D\cup D'}$ for every $D'\subseteq V\setminus D$, proving \eqref{eq:psid}. If $D\cup D'$ is not complete in $\mathcal{G}$, by Proposition~\ref{prop:grap} $\theta_{D \cup D'}^V=0$ and also any parameter referred to a set that contains $D\cup D'$ is null. Consequently, we know that $\theta_{D\cup D'}^{D\cup D'}=0=\psi_{D\cup D'}$ since $\theta_{D \cup D'}^{D \cup D'}=\sum_{D''\subseteq V\setminus(D\cup D')}\theta_{D\cup D'\cup D''}^V$. If $D\cup D'$ is complete in $\mathcal{G}$, then $D\cup D'\subseteq C$ for a clique $C$. Thus, we divide $V\setminus(D\cup D')$ into the disjoint sets $C\setminus(D\cup D')$ and $V\setminus C$ and we obtain
\begin{equation*}
    \theta_{D\cup D'}^{D\cup D'} = \sum_{D''\subseteq C\setminus(D\cup D')} \sum_{D'''\subseteq V\setminus C} \theta_{D\cup D'\cup D''\cup D'''}^{V} = \sum_{D''\subseteq C\setminus(D\cup D')} \theta_{D\cup D'\cup D''}^{C} = \psi_{D\cup D'},
\end{equation*}
where the last equality is \eqref{eq:psi} applied to $D\cup D'$, so the value does not depend on the chosen clique. Thus, each $\theta_{D\cup D'}^{D\cup D'}$ coincides with $\psi_{D\cup D'}$, obtaining \eqref{eq:psid}. Then,  the vector $\theta^V$ is determined by $\theta^{C_1},\dots,\theta^{C_r}$.

\subsection{Proof of Proposition~\ref{prop:ext}}
\label{app:eta}
To prove (i) we apply \eqref{eq:chi} to our model. We can substitute $F_i(X_i)>u$ with $\bar F_i(X_i)<1-u$, so
\begin{equation*}
    (1+X_i)^{-\theta^i}<1-u \quad \iff \quad 1+X_i > (1-u)^{-1/\theta^i},
\end{equation*}
and analogously for $j$. Hence, the numerator of \eqref{eq:chi} is the bivariate survival function
\begin{equation*}
    \bar F(x_i,x_j) = (1+x_i)^{-\theta_i^{ij}}(1+x_j)^{-\theta_j^{ij}}(1+x_i+x_j)^{-\theta_{ij}^{ij}}
\end{equation*}
evaluated at $1+x_i = (1-u)^{-1/\theta^i}$ and $1+x_j = (1-u)^{-1/\theta^j}$, so that the first term is $(1-u)^{\theta_i^{ij}/\theta^i}$, the second one $(1-u)^{\theta_j^{ij}/\theta^j}$ and the joint term $[(1-u)^{-1/\theta^i}+(1-u)^{-1/\theta^j}-1]^{-\theta_{ij}^{ij}}$. Considering also the denominator, we get exactly \eqref{eq:chiu} proving (i).

For (ii) we consider the limit of \eqref{eq:chiu} when $u$ goes to $1$. At first we suppose $\theta^i=\theta^j=\theta_{ij}^{ij}$ and so $\theta_i^{ij}=\theta_j^{ij}=0$. Therefore,
\begin{equation*}
    \chi_{ij}(u) = (1-u)^{-1} \left[2(1-u)^{-1/\theta_{ij}^{ij}}-1 \right]^{-\theta_{ij}^{ij}},
\end{equation*}
and so when $u$ tends to $1$, since $2(1-u)^{-1/\theta_{ij}^{ij}}-1 \sim 2(1-u)^{-1/\theta_{ij}^{ij}}$, we get $\chi_{ij}=2^{-\theta_{ij}^{ij}}$. Otherwise, if $\theta^i=\theta^j\neq\theta_{ij}^{ij}$, the two terms in the brackets have the same order and $\chi_{ij}(u) \sim 2^{-\theta_{ij}^{ij}} (1-u)^{(\theta^i-\theta_{ij}^{ij})/\theta^i}$ goes to zero. Finally, if $\theta^i\neq\theta^j$, without loss of generality $\theta^i<\theta^j$, then $(1-u)^{-1/\theta^i}$ dominates $(1-u)^{-1/\theta^j}$ leading to $\chi_{ij}(u) \sim (1-u)^{\theta_j^{ij}/\theta^j}$, that goes to zero since $\theta_j^{ij}=\theta^j-\theta_{ij}^{ij}\ge\theta^j-\theta^i>0$.

Now we prove (iii). First, we rescale each margin to obtain standard unit-Pareto variables applying $X_i^* = (1+X_i)^{\theta^i}$, which yields $\mathrm{Pr}(X_i^*>x)=x^{-1}$. For the joint tail we have
\begin{equation*}
    \mathrm{Pr}(X_i^*>x,X_j^*>x) = \mathrm{Pr}\!\left(X_i>y_i,\;X_j>y_j\right),
\end{equation*}
with $y_i=x^{1/\theta^i}-1$ and $y_j=x^{1/\theta^j}-1$. Substituting these in the joint survival, the subsets $A$ containing only $i$, only $j$, or both give respectively $1+\sum_{k\in A}y_k$ equal to $x^{1/\theta^i}$, $x^{1/\theta^j}$ and $x^{1/\theta^i}+x^{1/\theta^j}-1$. This leads to
\begin{equation*}
    \mathrm{Pr}(X_i^*>x,X_j^*>x) = x^{-\frac{\theta^i-\theta_{ij}^{ij}}{\theta^i}} x^{-\frac{\theta^j-\theta_{ij}^{ij}}{\theta^j}} \left(x^{\frac{1}{\theta^i}}+x^{\frac{1}{\theta^j}}-1\right)^{-\theta_{ij}^{ij}}.
\end{equation*}
If $\theta^i>\theta^j$, the last factor is asymptotically equivalent to $x^{-\theta_{ij}^{ij}/\theta^j}$, giving a joint-tail exponent $2-\theta_{ij}^{ij}/\theta^i$, and symmetrically if $\theta^j>\theta^i$. If $\theta^i=\theta^j=t$, both terms contribute equally and $\mathrm{Pr}(X_i^*>x,X_j^*>x)
\sim 2^{-\theta_{ij}^{ij}}x^{-\left(2-\theta_{ij}^{ij} /t\right)}$. Thus, in general,
\begin{equation*}
    \mathrm{Pr}(X_i^*>x,X_j^*>x)
    \sim c_{ij}x^{-\left(2-\theta_{ij}^{ij}/\max\{\theta^i,\theta^j\}\right)},
    \qquad
    c_{ij}=\begin{cases}2^{-\theta_{ij}^{ij}},&\theta^i=\theta^j,\\1,&\theta^i\neq\theta^j.\end{cases}
\end{equation*}
The constant changes the slowly varying factor but not the exponent, proving \eqref{eq:eta}. Since $0\leq\theta_{ij}^{ij}\leq\min\{\theta^i,\theta^j\}$, it follows that $\eta_{ij}\in[1/2,1]$.

\subsection{Proof of Corollary~\ref{prop:ad}}
\label{app:propad}
We first show that (ii) implies (iii). For each $i \in A$ we can write $\theta^i= \theta_A^A + \sum_{D \subset A \setminus \{i\}}\theta_{D\cup\{i\}}^A$. Since $\theta_D^A=0$ for each $\emptyset \neq D \subset A$, then $\sum_{D \subset A \setminus \{i\}}\theta_{D\cup\{i\}}^A=0$ for each $i \in A$ and so $\theta^i=\theta_A^A$. Now we show that the (iii) implies (i). We assume $\theta^i=\theta_A^A$ for each $i \in A$. Since for each $i,j \in A$ we have $\theta_A^A \leq \theta_{ij}^{ij}\leq \theta^i$ and $\theta^A_A \leq \theta_{ij}^{ij}\leq \theta^j$, then $\theta^i=\theta^j=\theta_{ij}^{ij}$, and by Proposition~\ref{prop:ext}, $\chi_{ij}>0$. Finally, we show that (i) implies (ii). It follows from Proposition~\ref{prop:ext} that for each pair $(X_i,X_j)$ in $X_A$ it holds $\eta_{ij}=1$ if and only if $\theta_{ij}^{ij} = \theta^i = \theta^j$ for each $i,j \in A$. If there exists a non-empty subset $D' \subset A$ such that $\theta_{D'}^A \neq 0$, then for $i \in D',j\in A \setminus D'$ we have that $\theta^i>\theta_{ij}^{ij}$ violating the initial condition.

\subsection{Proof of Proposition~\ref{cor:ad}}
\label{app:corad}
For an AD pair $i,j$, Proposition~\ref{prop:ext} gives $\theta^i=\theta^j=\theta_{ij}^{ij}$. Since the parameters are non-negative, every set $H$ with $\theta_H^V>0$ contains $i$ if and only if it contains $j$. Along an AD path this equivalence propagates, so every pair of vertices in its connected component shares all positive latent components and has equal marginal sums. Each such pair is therefore AD, proving completeness.

For the boundary identity, let $i\notin D$ be adjacent to some $k\in D$. By the additional assumption on $E$, $\theta_{ik}^{ik}>0$, so a positive parameter is indexed by a set containing $i,k$. The preceding equivalence implies that this set contains every $j\in D$, hence $\theta_{ij}^{ij}>0$ and $i$ is adjacent to every $j\in D$. The reverse inclusion of boundaries is immediate, proving the identity.

\subsection{Proof of Proposition~\ref{prop:density}}
\label{app:density}
The survival function can also be expressed  as
\begin{equation}
\label{eq:survn}
    \bar F(x_V) =  \exp\bigg\{ -\sum_{\emptyset \neq D \subseteq V} \theta_D \log \bigg( 1 + \sum_{j \in D} x_j \bigg) \bigg\}.
\end{equation}
Write $\mathcal P(A)$ for the set of partitions of $A$ into non-empty blocks. We want to derive the joint density function as $f(x_V) = (-1)^p\,\partial^p\bar F(x_V)/\partial x_1\cdots\partial x_p$, and we exploit the multivariate Faà di Bruno formula \citep{hardy2006}, which gives the mixed derivatives of a composite function with respect to different variables. The derivative of the exponential function is the function itself, so for every non-empty $A\subseteq V$ we get
\begin{equation}
\label{eq:derfaa}
    \frac{\partial^{|A|}\bar F(x_V)}{\partial x_A}=\bar F(x_V)\sum_{\pi\in\mathcal P(A)}\prod_{B\in\pi}\frac{\partial^{|B|}\log\bar F(x_V)}{\partial x_B}.
\end{equation}
Then, for every $\emptyset\neq B\subseteq D\subseteq V$, the function $\log\big(1+\sum_{j\in D}x_j\big)$ depends on $x_B$ only through the sum, whose derivative with respect to each $x_j$ is one, so that
\begin{equation*}
    \frac{\partial^{|B|}}{\partial x_B}\log\Big(1+\sum_{j\in D}x_j\Big)=(-1)^{|B|-1}(|B|-1)!\,\Big(1+\sum_{j\in D}x_j\Big)^{-|B|},
\end{equation*}
while this derivative is null when $B\not\subseteq D$. Thus, since $\log\bar F(x_V)=-\sum_{D}\theta_D\log\big(1+\sum_{j\in D}x_j\big)$ and writing the sets that contain $B$ as $B\cup D'$,
\begin{equation*}
    \frac{\partial^{|B|}\log\bar F(x_V)}{\partial x_B}=(-1)^{|B|}(|B|-1)!\sum_{D'\subseteq V\setminus B}\frac{\theta_{B\cup D'}}{\big(1+\sum_{j\in B\cup D'}x_j\big)^{|B|}}.
\end{equation*}
We substitute these derivatives in \eqref{eq:derfaa}. Since the blocks of $\pi$ are a partition of $A$, the product of the signs $(-1)^{|B|}$ is equal to $(-1)^{|A|}$, so that, multiplying both sides by $(-1)^{|A|}$, we obtain
\begin{equation}
\label{eq:fau}
    (-1)^{|A|}\frac{\partial^{|A|}\bar F(x_V)}{\partial x_A}=\bar F(x_V)\sum_{\pi\in\mathcal P(A)}\prod_{B\in\pi}\left[(|B|-1)!\sum_{D'\subseteq V\setminus B}\frac{\theta^V_{B\cup D'}}{\big(1+\sum_{j\in B\cup D'}x_j\big)^{|B|}}\right].
\end{equation}
For $A=V$, the left-hand side is the density $f(x_V)$, and so we obtain \eqref{eq:densfaa}.

\subsection{Proof of Proposition~\ref{prop:censored}}
\label{app:censored}
We start evaluating the contribution of the observation as the derivative of the joint distribution function with respect to the observed variables, as in \eqref{eq:censur}. By inclusion-exclusion on the variables in $J^{(k)}$, we derive
\begin{equation*}
    \mathrm{Pr}\big(X_{J^{(k)}}\leq x^{(k)}_{J^{(k)}},\,X_{V\setminus J^{(k)}}\leq u_{V\setminus J^{(k)}}\big)=\sum_{S\subseteq J^{(k)}}(-1)^{|S|}\,\mathrm{Pr}\big(X_S>x^{(k)}_S,\,X_{V\setminus J^{(k)}}\leq u_{V\setminus J^{(k)}}\big).
\end{equation*}
Each term in the sum depends only on the components $x_j$ such that $j\in S$. Thus, the mixed derivative with respect to all the variables in $J^{(k)}$ is zero unless $S=J^{(k)}$. Hence,
\begin{equation*}
    L\big(\theta^V;\tilde x^{(k)}_V\big)=(-1)^{|J^{(k)}|}\frac{\partial^{|J^{(k)}|}}{\partial x_{J^{(k)}}}\, \mathrm{Pr}\big(X_{J^{(k)}}>x^{(k)}_{J^{(k)}},\,X_{V\setminus J^{(k)}}\leq u_{V\setminus J^{(k)}}\big).
\end{equation*}
Now we write also the event on the censored variables through exceedances. Similarly to the previous computation, by inclusion-exclusion on the censored variables,
\begin{align*}
    \mathrm{Pr}\big(X_{J^{(k)}} >x^{(k)}_{J^{(k)}},\,X_{V\setminus J^{(k)}}\leq u_{V\setminus J^{(k)}}\big)
    &=\sum_{D\subseteq V\setminus J^{(k)}}(-1)^{|D|}\,\mathrm{Pr}\big(X_{J^{(k)}}>x^{(k)}_{J^{(k)}},\,X_D>u_D\big)\\
    &=\sum_{D\subseteq V\setminus J^{(k)}}(-1)^{|D|}\,\bar F\big(\tilde x^{(k,D)}\big),
\end{align*}
where the zero components of $\tilde x^{(k,D)}$ give no condition, since the variables are positive. Then, by \eqref{eq:fau} with $A=J^{(k)}$, the derivative of each term with respect to $x_{J^{(k)}}$, multiplied by $(-1)^{|J^{(k)}|}$, is equal to
\begin{equation*}
    \bar F\big(\tilde x^{(k,D)}\big)\sum_{\pi\in\mathcal P(J^{(k)})}\prod_{B\in\pi}\left[(|B|-1)!\sum_{D' \subseteq V\setminus B}\frac{\theta^V_{B\cup D'}}{\big(1+\sum_{j\in B\cup D'}\tilde x^{(k,D)}_j\big)^{|B|}}\right],
\end{equation*}
and so we recover \eqref{eq:cens}.

\section{Mathematical details}
\renewcommand{\theequation}{B.\arabic{equation}}
\setcounter{equation}{0}

\subsection{Details for Algorithm~\ref{alg:gener}}
\label{app:bacro}
The details of our generating algorithm are based on a stochastic construction already exploited in \citet{bacro2025}. In particular, we consider the random variables introduced in the algorithm, where $G_D=0$ if $\theta_D^V=0$ and $G_D \sim \mathrm{Gamma}(\theta_D^V, 1)$ if $\theta_D^V>0$, for every $\emptyset \neq D \subseteq V$. We recall that the Laplace transform of $G_D$ for any $s \ge 0$ is $\mathbb{E}\left[ e^{-s G_D} \right] = (1 + s)^{-\theta_D^V}$ and this also considers the case $\theta_D^V=0$, since both sides are equal to one. We have also defined the random sums $L_j = \sum_{D' \subseteq V\setminus \{j\}} G_{D' \cup \{j\}}$ and, because in the definition of the model we have imposed $\sum_{D' \subseteq V\setminus \{j\}} \theta^V_{D' \cup \{j\}} > 0$, each $L_j$ is strictly positive almost surely. Conditionally on the random vector ${L} = (L_j)_{j \in V}$, let $X_j$, for $j \in V$, be independent exponential random variables with rate parameters $L_j/\lambda_j$, so $X_j \mid {L} \sim \mathrm{Exp}(L_j/\lambda_j)$. Thus, the conditional joint survival function given ${L}$ is simply the product of their individual survival probabilities
\begin{equation*}
\label{eq:px}
    P(X_V > x_V \mid {L}) = \prod_{j \in V} P(X_j > x_j \mid L_j) = \prod_{j \in V} e^{-L_j x_j/\lambda_j} = \exp\left( - \sum_{j \in V} \frac{L_j x_j}{\lambda_j} \right).
\end{equation*}
To find the unconditional survival function of $X_V$, we integrate out ${L}$ using the law of total expectation
\begin{equation*}
    P(X_V > x_V) = \mathbb{E}_{{L}}\left[ \exp\left( - \sum_{j \in V} \frac{L_j x_j}{\lambda_j} \right) \right].
\end{equation*}
Substituting $L_j = \sum_{D' \subseteq V \setminus \{j\}} G_{D' \cup \{j\}}$ into the exponent and interchanging the order of summation, we get
\begin{equation*}
    \sum_{j \in V} \frac{L_j x_j}{\lambda_j} = \sum_{j \in V} \left( \sum_{D' \subseteq V \setminus \{j\}} G_{D' \cup \{j\}} \right) \frac{x_j}{\lambda_j} = \sum_{\emptyset \neq D \subseteq V} G_D \left( \sum_{j \in D} \frac{x_j}{\lambda_j} \right).
\end{equation*}
Now, we substitute this sum back into the expectation
\begin{equation*}
    P(X_V > x_V) = \mathbb{E}\left[ \exp\left( - \sum_{\emptyset \neq D \subseteq V} G_D \sum_{j \in D} \frac{x_j}{\lambda_j} \right) \right].
\end{equation*}
Since the $G_D$ variables are mutually independent, the expectation of the product equals the product of expectations
\begin{equation*}
    P(X_V > x_V) = \prod_{\emptyset \neq D \subseteq V} \mathbb{E}\left[ \exp\left( - G_D \sum_{j \in D} \frac{x_j}{\lambda_j} \right) \right].
\end{equation*}
Using the Laplace transform formula $\mathbb{E}[e^{-s G_D}] = (1 + s)^{-\theta_D^V}$ with $s = \sum_{j \in D} \frac{x_j}{\lambda_j}$
\begin{equation*}
    P(X_V > x_V) = \prod_{\emptyset \neq D \subseteq V} \left( 1 + \sum_{j \in D} \frac{x_j}{\lambda_j} \right)^{-\theta_D^V} = \bar F(x_V).
\end{equation*}
Thus, $X_V \sim \mathrm{MP}(\theta^V,\lambda_V)$ can be specified through a hierarchical representation where the random vector is defined componentwise by $X_j=\lambda_j E_j/L_j$, where $(E_1,\dots,E_p)$ are independent exponential random variables with unit rate and $L$ is defined as above such that $L$ is independent of each $E_j$. 

\subsection{Identifiability of the clique-based composite likelihood}
\label{app:clique}
First, we note that every term of the composite likelihood is referred to the marginal distribution of a clique, so the maximization of $\ell^c_n$ considers only the distribution of $X_{C_1},\dots,X_{C_r}$. By Theorem~\ref{prop:marcomp} these distributions uniquely determine the distribution of $X_V$ and, consequently, $\theta^V$. Thus, the clique-based composite likelihood identifies the model. However, if we do not consider all the cliques of the graph, for example using only pairs when a clique has three variables, then the parameters cannot be uniquely recovered and different values for $\theta^V$ lead to the same likelihood.

\bibliography{references}

\appendix
\renewcommand{\thesection}{S\arabic{section}}
\renewcommand{\thefigure}{S\arabic{figure}}
\renewcommand{\thetable}{S\arabic{table}}
\renewcommand{\theequation}{S\arabic{equation}}
\renewcommand{\theHfigure}{S\arabic{figure}}
\renewcommand{\theHtable}{S\arabic{table}}
\renewcommand{\theHequation}{S\arabic{equation}}
\setcounter{figure}{0}
\setcounter{table}{0}
\setcounter{equation}{0}

\clearpage
\begin{center}
{\Large\bfseries Supplementary Material}
\end{center}

\section{Correspondence of the MP with existing distributions}
\label{app:furman}
The $\mathrm{MP}$ distribution generalizes the constructions described in \citet{arnold1983} and \citet{Su_Furman_2017}. In the first case, the joint survival function can be recovered by setting $\theta_D^V=0$ for all $D$ with $|D|<|V|$, and $\theta_V^V=\alpha$. For the second case, their construction considers $p+1$ positive parameters, with coefficients $c_{ji}\in\{0,1\}$ indicating whether variable $X_j$ is influenced by the $i$-th parameter. Clearly, for each $j \in V$ at least one $c_{ji}$ must be equal to $1$, to avoid a degenerate marginal distribution. Their survival function can be written as
\begin{equation*}
\bar F(x_V)
= \prod_{i=1}^{p+1}
\bigg(1 + \sum_{j=1}^p \frac{c_{ji}}{\lambda_j} x_j \bigg)^{-\gamma_i},
\end{equation*}
where $\gamma_i$ are positive parameters for $i=1,\dots,p+1$.

To express this survival function in our parameterization, define $D_i=\{j\in V:c_{ji}=1\}$ for $i=1,\dots,p+1$. For each non-empty $D\subseteq V$, set
\begin{equation*}
    \theta_D^V=\sum_{i:\,D_i=D}\gamma_i,
\end{equation*}
where an empty sum equals zero. If several $D_i$ coincide, their parameters are summed. Empty $D_i$ contribute a factor of one and are omitted. The condition that every row has at least one $c_{ji}=1$ guarantees $\theta^j>0$ for every $j$. The number of positive parameters is the number of distinct non-empty $D_i$. The same aggregation applies to Gamma-convolution constructions with a different number of latent components \citep{bacro2025}.

\section{Examples of computations for the density function}
\label{app:exrec}
We consider a simple case with $p=3$, so $X_V=(X_1,X_2,X_3)$. The joint survival function is
\begin{align*}
    \bar F(x_V) =
    &\bigl( 1 + x_1 \bigr)^{-\theta_1} \bigl( 1 + x_2 \bigr)^{-\theta_2} \bigl( 1 + x_3 \bigr)^{-\theta_3} \bigl( 1 + x_1 + x_2 \bigr)^{-\theta_{12}}\\
    &\bigl( 1 + x_1 + x_3 \bigr)^{-\theta_{13}}
    \bigl( 1 + x_2 + x_3 \bigr)^{-\theta_{23}} \bigl( 1 + x_1 + x_2 + x_3 \bigr)^{-\theta_{123}}.
\end{align*}
The possible positivity of the parameter $\theta_{123}$ determines the presence of the term $(1 + x_1 + x_2 + x_3)$, which corresponds to the trivariate interaction. Without this term, the joint survival function could be decomposed into univariate and bivariate factors. The previous equation can be rewritten in the exponential form as
\begin{align*}
\bar F(x_V)
=
\exp \bigg\{&
-\theta_1 \log(1+x_1)
-\theta_2 \log(1+x_2)
-\theta_3 \log(1+x_3)
-\theta_{12}\log(1+x_1+x_2)\\*
&-\theta_{13}\log(1+x_1+x_3)
-\theta_{23}\log(1+x_2+x_3)
-\theta_{123}\log(1+x_1+x_2+x_3)
\bigg\}.
\end{align*}
Applying the derivative formula to calculate the trivariate density we obtain

\scriptsize{
\begin{align*}
f(x_1,x_2,x_3)
=&\;
\bar F(x_V)
\Bigg[
\left(
\frac{\theta_1}{1+x_1}
+\frac{\theta_{12}}{1+x_1+x_2}
+\frac{\theta_{13}}{1+x_1+x_3}
+\frac{\theta_{123}}{1+x_1+x_2+x_3}
\right)
\\
&\times
\left(
\frac{\theta_2}{1+x_2}
+\frac{\theta_{12}}{1+x_1+x_2}
+\frac{\theta_{23}}{1+x_2+x_3}
+\frac{\theta_{123}}{1+x_1+x_2+x_3}
\right)
\\
&\times
\left(
\frac{\theta_3}{1+x_3}
+\frac{\theta_{13}}{1+x_1+x_3}
+\frac{\theta_{23}}{1+x_2+x_3}
+\frac{\theta_{123}}{1+x_1+x_2+x_3}
\right)
\\
&+
\left(
\frac{\theta_{12}}{(1+x_1+x_2)^2}
+\frac{\theta_{123}}{(1+x_1+x_2+x_3)^2}
\right)
\left(
\frac{\theta_3}{1+x_3}
+\frac{\theta_{13}}{1+x_1+x_3}
+\frac{\theta_{23}}{1+x_2+x_3}
+\frac{\theta_{123}}{1+x_1+x_2+x_3}
\right)
\\
&+
\left(
\frac{\theta_{13}}{(1+x_1+x_3)^2}
+\frac{\theta_{123}}{(1+x_1+x_2+x_3)^2}
\right)
\left(
\frac{\theta_2}{1+x_2}
+\frac{\theta_{12}}{1+x_1+x_2}
+\frac{\theta_{23}}{1+x_2+x_3}
+\frac{\theta_{123}}{1+x_1+x_2+x_3}
\right)
\\
&+
\left(
\frac{\theta_{23}}{(1+x_2+x_3)^2}
+\frac{\theta_{123}}{(1+x_1+x_2+x_3)^2}
\right)
\left(
\frac{\theta_1}{1+x_1}
+\frac{\theta_{12}}{1+x_1+x_2}
+\frac{\theta_{13}}{1+x_1+x_3}
+\frac{\theta_{123}}{1+x_1+x_2+x_3}
\right)
\\
&+
\frac{2\theta_{123}}
     {(1+x_1+x_2+x_3)^3}
\Bigg].
\end{align*}
}
\normalsize

\section{Additional results for flight delay application}
First, we show in Table~\ref{tab:joint} the number of joint exceedances considering the marginal thresholds.
\begin{table}[h!]
  \centering
  \small
  \caption{Number of joint threshold exceedances for each pair of airports.}
  \label{tab:joint}
  \begin{tabular}{lrrrrrr}
    \toprule
    Airport & CLE & CVG & MEM & HNL & KOA & LIH \\
    \midrule
    CLE & 520 & 313 & 212 & 54 & 54 & 46 \\
    CVG & 313 & 520 & 216 & 45 & 41 & 32 \\
    MEM & 212 & 216 & 520 & 66 & 55 & 51 \\
    HNL & 54 & 45 & 66 & 520 & 233 & 212 \\
    KOA & 54 & 41 & 55 & 233 & 520 & 188 \\
    LIH & 46 & 32 & 51 & 212 & 188 & 520 \\
    \bottomrule
  \end{tabular}
\end{table}
Clearly, since we have selected the thresholds based on the marginal quantiles, each airport has $520$ exceedances. The presence of the two different groups is evident, since in each group the number of co-exceedances is much higher. The pair $(\mathrm{CLE},\mathrm{CVG})$ presents $313$ joint exceedances; indeed, its pairwise interaction parameter is the largest among the estimates. Between different groups, the numbers of co-exceedances are close to $52$, which is the expected value under independence, with the largest value $66$ for the pair $(\mathrm{MEM},\mathrm{HNL})$.

\begin{figure}[t!]
    \centering
    \includegraphics[width=\linewidth]{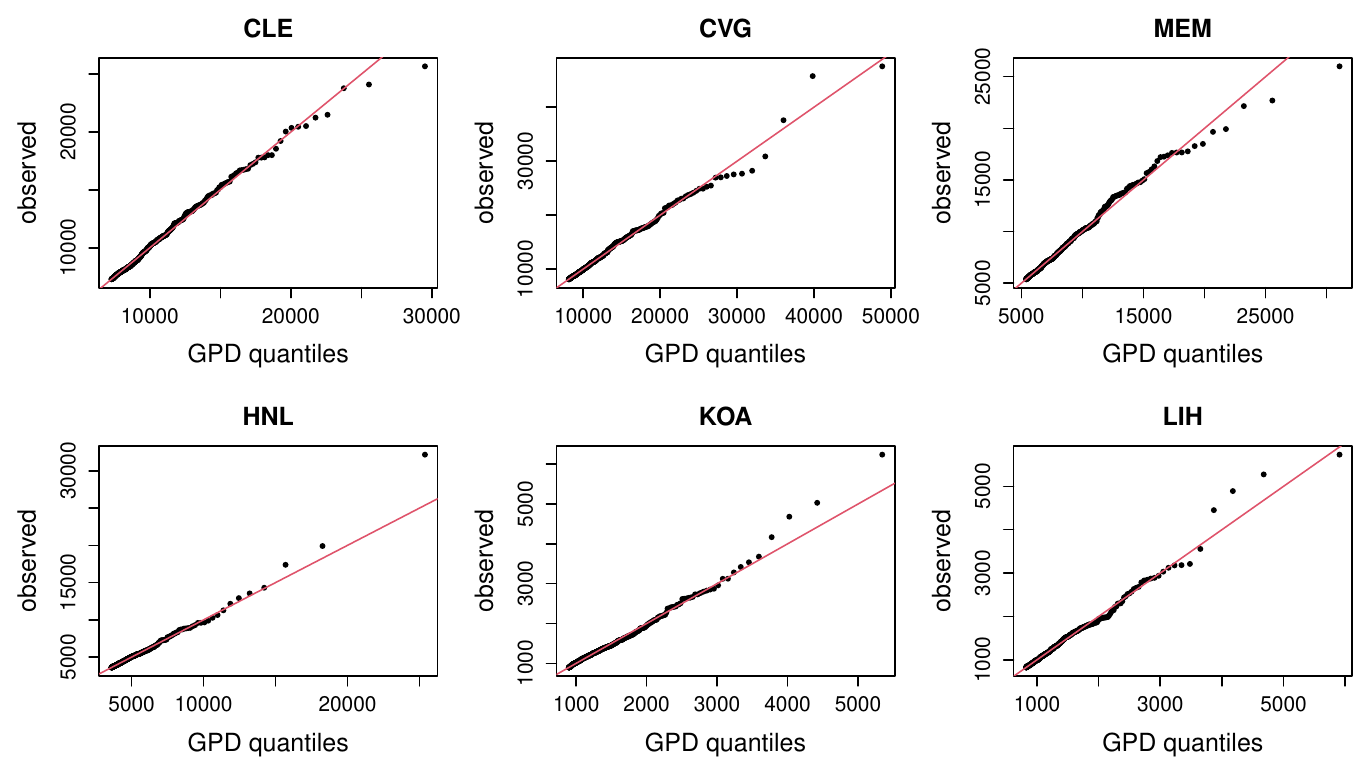}
    \caption{QQ-plots of the observed delays above the thresholds compared to the quantiles of the fitted GP distributions, for the six airports.}
    \label{fig:add1}
\end{figure}

Figure~\ref{fig:add1} shows QQ-plots comparing the threshold excesses at each airport with the fitted GP distributions.
These QQ-plots are used to assess the GP fit. The estimated marginal shape parameters $\xi_j$ are all positive, which is consistent with heavy marginal tails but does not by itself establish goodness of fit.

\begin{figure}[t!]
    \centering
    \includegraphics[width=\linewidth]{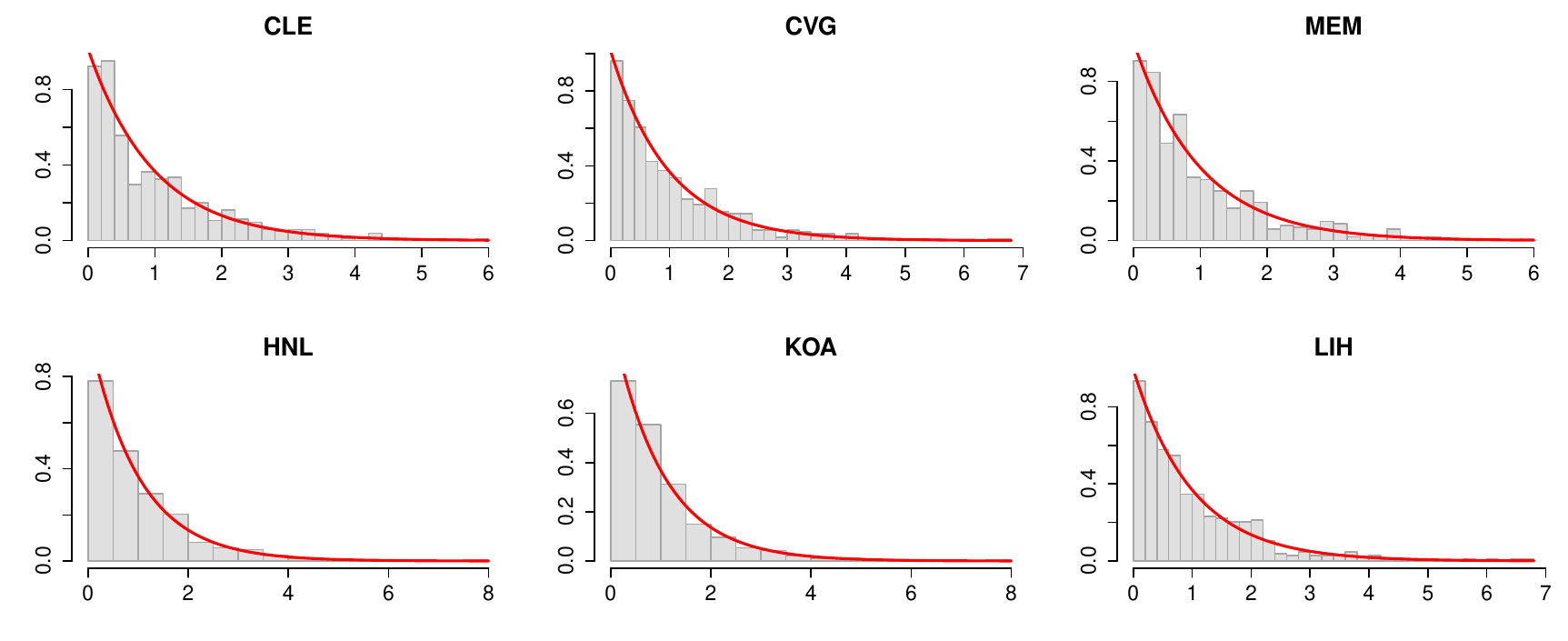}
    \caption{Comparison of transformed threshold excesses with exponential densities implied by the composite-likelihood fit, for the six airports.}
    \label{fig:mar}
\end{figure}

Then, Figure~\ref{fig:mar} shows the reconstruction of the marginal distributions using composite likelihood.
No constraints are imposed on the marginal sums $\theta^j$. For a standardized MP margin $Y_j$ censored at $v=9$, define $Z_j=\log\{(1+Y_j)/(1+v)\}$ conditional on $Y_j>v$. Then $Z_j$ has an exponential distribution with rate $\theta^j$, whose target value under marginal standardization is one. This transformation, rather than the raw Pareto-scale values, provides the exponential diagnostic.

\end{document}